\documentclass[10pt,journal,compsoc]{IEEEtran}
\usepackage{cite}
\usepackage{amsmath,amssymb,amsfonts}
\usepackage{amsthm}
\usepackage{algorithmic}
\usepackage{algorithm}
\usepackage{graphicx}
\usepackage{caption}
\usepackage{cuted}
\usepackage{array}
\usepackage{textcomp}
\usepackage{xcolor}
\usepackage{tikz}
\usepackage{rotating}
\usepackage{pdflscape}
\usepackage{hyperref}
\usepackage{capt-of}
\usetikzlibrary{calc}
\usetikzlibrary{arrows.meta,calc,fit,positioning}
\usepackage{mathtools}
\mathtoolsset{showonlyrefs}

\definecolor{stateblue}{RGB}{227,238,252}
\definecolor{stateorange}{RGB}{255,239,218}
\definecolor{stategreen}{RGB}{229,244,229}
\definecolor{statepurple}{RGB}{241,232,250}
\definecolor{obsgray}{RGB}{247,247,247}
\definecolor{mzero}{RGB}{230,240,255}
\definecolor{mone}{RGB}{255,239,220}
\definecolor{mtwo}{RGB}{230,245,230}
\definecolor{sharedbox}{RGB}{245,245,245}

\newtheorem{lemma}{Lemma}
\newtheorem{remark}{Remark}
\newtheorem{assumption}{Assumption}
\newtheorem{proposition}{Proposition}
\ifCLASSINFOpdf
\else
\fi
\begin{document}
%
\title{Bio-Inspired Resilient Collective Decision-Making and Allocation in Robot Swarms Under Contagious Attacks}
%
%
%
%

\author{Baike~She,~\IEEEmembership{Senior Member,~IEEE,}
        Yanwei~Du,~\IEEEmembership{Member,~IEEE,} Patricio A. Vela,~\IEEEmembership{Member,~IEEE,} 
        and~Matthew Hale,~\IEEEmembership{Senior Member,~IEEE}
\IEEEcompsocitemizethanks{\IEEEcompsocthanksitem Baike She and Matthew Hale are  with the School
of Electrical and Computer Engineering, 
Yanwei Du and Patricio A. Vela are with the School
of Electrical and Computer Engineering and the Institute for Robotics and Intelligent Machines,
Georgia Institute of Technology, Atlanta,
GA, 30332. 
\protect\\
E-mail: shebaike@gmail.com
}
}

\IEEEtitleabstractindextext{%

\begin{abstract}
Collective decision-making and task allocation in robot swarms rely on local interactions that can also spread malicious behavior. As compromised robots influence their neighbors, the swarm can select undesirable tasks or leave preferred tasks understaffed. We develop a distributed framework for resilient collective decision-making and task allocation under such attacks. Inspired by honeybee nest-site selection, our nominal model ($\mathcal{M}_0$) couples multi-task selection and allocation through recruitment, cross-inhibition, quorum sensing, and commitment and release based on local occupancy. In the attack model ($\mathcal{M}_1$), malicious behavior spreads through local interactions, and infected robots persistently advocate undesirable tasks or abandon commitments. The defense model ($\mathcal{M}_2$) combines information discounting, transmission mitigation, and repulsive motion. We derive probabilistic bounds on local decision errors, characterize negative feedback in allocation, and analyze how the defenses limit malicious influence and propagation. In simulations with $800$ agents, transmission mitigation improves allocation by suppressing propagation. In simulations with $50$ mobile robots, attacks reduce the allocation success rate from $90\%$ to $30\%$, and the defenses raise it to $85\%$. Hardware experiments with $18$ robots show that the defenses maintain sufficient allocation to preferred tasks under attack.    
\end{abstract}
\begin{IEEEkeywords}
Robot swarms, collective decision-making, contagious attacks, distributed defense, multi-agent systems.
\end{IEEEkeywords}}

\maketitle


\section{Introduction}
Collective decision-making is common in nature, such as in ants, honeybees, and fish, where groups use local interactions to make collective choices and perform different tasks~\cite{conradt2005consensus,ward2008quorum}. 
These collective behaviors have inspired decision-making
algorithms for robot swarms, where individual robots use local information
and interactions to collectively perform tasks without centralized
coordination~\cite{brambilla2013swarm,zakir2026bio,ebert2018multi}.
One representative example is the best-of-$n$ problem inspired by honeybees,
where a swarm collectively selects the best nest site from $n\geq2$ potential
candidates~\cite{seeley2004group}. 
This mechanism has further inspired best-of-$n$ algorithms in swarm robots, where a group of robots reaches consensus on the best option or task from multiple candidates~\cite{valentini2017best}. 
Existing best-of-$n$ problems have investigated different aspects of collective decision-making, including decision dynamics and convergence~\cite{reina2017model}, adaptation to option qualities~\cite{prasetyo2019collective}, the effects of spatial geometry and quorum
sensing~\cite{cai2022geometry}, and the roles of cross-inhibition and stubborn or zealot individuals~\cite{reina2023cross}. 
These works study 
how local interactions among agents
can lead to a collective decision toward a preferred alternative. \textcolor{black}{While existing best-of-n algorithms provide a distributed approach for selecting a preferred alternative through local interactions, robot swarms may need to collectively select multiple tasks and allocate agents among them according to their requirements. Moreover, selecting multiple tasks alone does not determine how agents should be distributed among them.}
Motivated by \textcolor{black}{this challenge,
our first objective is to develop a collective decision-making and task allocation framework that enables the swarm to select multiple preferred tasks and allocate agent among them through local interactions.} 


The same local interactions that enable collective
decision-making and task allocation can also
\textcolor{black}{facilitate the propagation of malicious behavior.}
\textcolor{black}{In particular, an attacker may initially compromise one or a few robots by introducing contagious malicious software or viruses to disrupt collective performance. These compromised robots may infect other robots through local interactions, causing additional agents to provide misleading information or disrupt their assigned tasks. Similar spreading processes have been observed}
in social insect colonies, where infectious diseases can change how individuals interact, move,
and perform collective tasks within a group~\cite{li2023behavioural}. 
\textcolor{black}{Such} processes have also been studied in networked engineering
systems, where viruses, malware, or malicious behavior can propagate through the underlying interaction network.
For example, malicious viruses can propagate
through cyber-physical or communication networks~\cite{mishra2013mathematical,zhuang2023spatiotemporal}, misinformation can spread through network interactions~\cite{bayiz2025optimal}, and adversarial behavior can spread among agents in multi-agent systems and disrupt distributed coordination~\cite{wang2022resilient}.
\textcolor{black}{Unlike attacks involving a fixed set of malicious agents~\cite{strobel2020blockchain,strobel2023robot,mayya2021resilient}, contagious attacks can progressively compromise additional robots and disrupt collective decision-making and task allocation.}
Motivated by infectious disease spreading dynamics in nature and malware propagation in  networked systems, \textcolor{black}{our second objective is to model contagious malicious behavior that propagates through the same local interaction network used for collective decision-making and task allocation, and investigate how such attacks disrupt collective performance as malicious behavior spreads through the swarm.
In particular, infected robots may disrupt collective decision-making by persistently promoting undesired tasks and/or affect task allocation by abandoning their commitments, corresponding to zealot and starvation attacks, respectively.}

\textcolor{black}{To address the disruption caused by contagious malicious attacks, we aim to develop defense mechanisms that allow robot swarms to maintain collective decision-making and task allocation under such attacks. In nature,}
biological groups can develop collective mechanisms to reduce the
effects of contagious threats \textcolor{black}{while maintaining important group functions}. For example, animal groups can reduce interactions with infected individuals, alter contact patterns, or modify their social activities to limit disease transmission while maintaining important collective functions~\cite{stroeymeyt2018social,stockmaier2021infectious}. 
\textcolor{black}{In particular}, ant colonies can modify interactions between colony members in response to pathogen exposure, in order to reduce disease transmission and to preserve the organization and functioning of the colony~\cite{stroeymeyt2018social}.
Motivated by these biological defense mechanisms, our third objective is to develop a distributed defense framework that limits the impact of contagious malicious attacks while maintaining collective decision-making and task allocation,  ultimately improving the resilience of the swarm. \textcolor{black}{By considering both malicious influence and propagation, the proposed defense framework allows us to examine how different bio-inspired defense mechanisms contribute to maintaining collective performance under contagious attacks.}

\textcolor{black}{Our work addresses the question of how robot swarms can maintain collective decision-making and task allocation when the same local interactions that enable coordination also allow contagious malicious behavior to spread. To address this question, we develop a bio-inspired framework that integrates collective decision-making and task allocation with contagious malicious behavior and distributed defense mechanisms. Our analytical results provide probabilistic error bounds on local collective decision-making and characterize the effects of  task allocation and defense mechanisms. Through agent-based simulations, we show that limiting malicious propagation plays an important role in maintaining collective allocation performance, while different defense mechanisms provide complementary benefits. Mobile robot simulations further demonstrate that the proposed defenses restore task allocation success close to that without attacks. We also demonstrate the framework through hardware experiments on physical mobile robots.}

The \textcolor{black}{remainder of the} paper is organized as follows. Section~\ref{sec_related_work} reviews related work and summarizes \textcolor{black}{our} contributions. Section~\ref{sec_problem_formulation} presents background and \textcolor{black}{the} mathematical formulation of the problem \textcolor{black}{we solve}. Section~\ref{sec_M0} introduces the collective decision-making and allocation framework. Section~\ref{sec_M1} incorporates contagious malicious behavior into the  framework. Section~\ref{sec_M2} proposes the bio-inspired distributed defense mechanisms.
Section~\ref{sec_Sim_Exp} illustrates the overall framework through simulations and validates the results through experiments on \textcolor{black}{mobile robots.}

\section{Related Work}
\label{sec_related_work}
Our work is related to three lines of research\textcolor{black}{:} collective decision-making and task allocation in robot swarms, malicious and contagious behavior in networked multi-agent systems, and resilient mechanisms against
malicious and contagious behavior. We review related work in these three areas separately and compare representative existing approaches with the proposed framework in~\ref{Table_related_work} in the Supporting Information. We then summarize the contributions of this work at the end.
\subsection{Collective Decision-Making and Task Allocation in Robot Swarms}
Collective decision-making has been widely studied in robot swarms, where robots use local interactions, such as \textcolor{black}{point-to-point} communication, to reach a decision at the population level without centralized coordination. One example is the best-of-$n$ problem, where a swarm selects the best option among multiple candidates~\cite{valentini2017best}. Previous studies have studied different aspects of this problem, including collective decision-making dynamics and convergence~\cite{reina2017model}, adaptation to option qualities~\cite{prasetyo2019collective}, the effects of spatial geometry and quorum sensing~\cite{cai2022geometry}, and the roles of cross-inhibition and stubborn or zealot individuals~\cite{reina2023cross}. Related studies have also developed fast decision-making in multi-agent systems through nonlinear dynamics and coupled opinion and action models using networked dynamics~\cite{leonard2024fast,aghbolagh2023coevolutionary,march2025non}.

Recent studies have extended collective decision-making beyond the best-of-$n$ setting. For example,~\cite{crosscombe2021collective,shan2023noise} considered  frameworks for ranking multiple alternatives rather than selecting only one option. In particular,~\cite{shan2023noise} studied a robot swarm that ranks multiple sites from best to worst using  voting. Best-$m$-of-$n$ problems have also been considered in settings where a human operator coordinates multiple robot swarms to select several preferred sites~\cite{grosh2020multi}. These studies consider the selection or ranking of multiple alternatives, but do not  allocate robots among the selected tasks according to their desired capacities. \textcolor{black}{Compared with these existing works, we develop a framework that integrates collective decision-making and task allocation.}

In addition,~\cite{korsah2013comprehensive,brutschy2014self} consider multi-robot task allocation, where robots are assigned among a predefined set of tasks according to task requirements, robot capabilities, or system objectives. In these formulations, the tasks to be serviced are specified in advance, whereas our framework uses collective decision-making to select a subset of tasks from multiple candidates and allocates agents among the selected tasks according to their desired capacities. 
\textcolor{black}{Unlike these works, the swarm in our framework identifies the best $m$ tasks among $n$ candidates through local interactions and allocates agents among the selected tasks according to their desired capacities. Thus, task selection and agent allocation are integrated within the same swarm framework.}

\subsection{Malicious and Contagious Behavior in Robot Swarms and Multi-Agent Systems}

Existing works have studied malicious and faulty agents in robot swarms and networked multi-agent systems. Byzantine or malicious robots can provide incorrect information and disrupt collective behavior. For example,~\cite{strobel2018managing} considered Byzantine robots that provide incorrect information during collective decision-making, while~\cite{strobel2023robot} introduced malicious robots that attempt to influence a collective sensing task. In multi-robot task allocation,~\cite{mayya2021resilient} studied degradation of robot capabilities caused by environmental disturbances or adversarial attacks. These models mainly consider a fixed or externally specified set of malicious, faulty, or degraded robots, \textcolor{black}{whereas we consider malicious states that propagate through local robot interactions, allowing a few initially compromised agents to disrupt collective performance as the infected population increases.}

In contrast, researchers have also studied harmful states or information that spread dynamically through network interactions. Epidemic spreading models provide a natural framework for describing such processes. For instance, compartmental models such as susceptible--infected--recovered ($SIR$) models describe transmission through contacts between susceptible and infected individuals~\cite{hethcote2000mathematics}. Similar spreading models have been used to describe malicious viruses in communication and cyber-physical systems~\cite{mishra2013mathematical,zhuang2023spatiotemporal}, as well as misinformation propagation through social networks~\cite{bayiz2025optimal,she2022networked}. In addition,~\cite{wang2022resilient} modeled an adversarial spreading process in which agents become faulty through an $SIR$ model and subsequently affect consensus.
\textcolor{black}{Different from existing work that mainly considers malicious spreading or its effects on consensus, our framework couples epidemic spreading dynamics with collective task selection and task allocation. In particular, infected agents can disrupt decision-making and/or task allocation, while the malicious state propagates through local robot interactions.} 


\subsection{Resilient Mechanisms Against Malicious and Spreading Behavior}
Different approaches, such as local information filtering, have been developed to reduce the effects of malicious agents in distributed systems~\cite{leblanc2013resilient}. For collective decision-making in swarms,~\cite{strobel2018managing,strobel2020blockchain} leveraged blockchain technology to detect inconsistent behavior and reduce the influence of Byzantine robots. Meanwhile,~\cite{strobel2023robot} developed a mechanism in which Byzantine robots gradually lose their ability to influence collective behavior. For adversarial spreading processes,~\cite{wang2022resilient} developed a resilient consensus algorithm that limits the influence of infected agents. In addition,~\cite{mayya2021resilient}~used robot reallocation to maintain task requirements when robot capabilities are degraded.

Existing resilient mechanisms for robot swarms mainly focus on reducing the influence of static or isolated adversaries. However, malicious states that can spread among agents have received much less attention. When malicious behavior is contagious, the defense mechanism should not only reduce the influence of infected agents, but also limit further propagation. For example,~\cite{gross2006epidemic} studied epidemic networks where susceptible individuals reduce contact with infected individuals. In ant colonies,~\cite{stroeymeyt2018social} showed that pathogen exposure changes the social interaction network in ways that reduce disease transmission while maintaining essential colony functions. Similarly,~\cite{stockmaier2021infectious} reviewed adaptive changes in social interactions across different animal groups, showing that responses to infectious diseases can limit pathogen spread without completely disrupting the core functions of the group.
These studies suggest that resilience against contagious attacks should consider both the influence and propagation of malicious behavior while preserving the core functionality of the swarm.
\textcolor{black}{Different from these studies, we develop a bio-inspired distributed defense framework that combines information discounting, transmission mitigation, and repulsive motion to reduce malicious influence and propagation while maintaining collective decision-making and task allocation. We use the framework to investigate how different defense mechanisms individually and jointly affect malicious propagation and collective performance under contagious attacks.}

\subsection{Contributions}
The main contributions of this paper are as multifold.
    \textcolor{black}{We develop a collective best-$m$ decision-making and task allocation model for robot swarms (Section~\ref{sec_M0}). Different from existing best-of-$n$ decision-making, our model integrates the selection of multiple preferred sites with agent allocation according to their desired capacities. We establish probabilistic error bounds on local recruitment and task selection (Propositions~\ref{prop_recruit_reliability} and~\ref{prop_quorum_reliability}) and characterize the negative feedback generated by cross-inhibition and the allocation mechanisms (Lemmas~\ref{Lem_inhibition} and~\ref{lem:allocation_feedback}).}

    \textcolor{black}{We model contagious malicious behavior through coupling disease spreading dynamics with collective tasks, to study how an initially small number of compromised agents can  disrupt collective performance as malicious state spreads via the swarm (Section~\ref{sec_M1}). 
    Specifically, we consider two bio-inspired malicious behaviors, i.e., zealot attacks that disrupt recruitment  by persistently promoting undesirable tasks and starvation attacks that disrupt task allocation by forcing infected agents to abandon their commitments.} 

    \textcolor{black}{We develop a bio-inspired  defense framework  that combines information discounting, transmission mitigation, and repulsive motion (Section~\ref{sec_M2}). These mechanisms reduce malicious influence on collective decisions, limit malicious propagation, and modify local interactions. We further characterize their local effects and investigate how they individually and jointly contribute to maintaining collective performance under contagious attacks (Proposition~\ref{prop_defense}).}

    \textcolor{black}{We evaluate the  framework through agent-based simulations, multi-robot simulations using the Robotarium simulator, and hardware experiments with physical GTernal robots on the Robotarium platform~\cite{wilson2020robotarium} (Section~\ref{sec_Sim_Exp}). The agent-based simulations show that transmission mitigation substantially improves allocation performance by reducing malicious propagation, while information discounting and repulsive motion provide complementary benefits. In mobile robot simulations with $50$ robots, the proposed defense mechanisms improve task allocation success rate from $30\%$ under attacks to $85\%$, approaching the $90\%$ success rate without attacks. Hardware experiments with $18$ robots further show that the proposed defenses maintain sufficient allocation to preferred tasks under contagious attacks.}
\subsection*{Notations}
For a vector $\mathbf{x}\in\mathbb{R}^{n}$, we use
$\|\mathbf{x}\|$ to denote its Euclidean norm.
For an event $A$, we define $\boldsymbol{1}\{A\}=1$ if $A$ occurs and $\boldsymbol{1}\{A\}=0$ otherwise.
We use $p(A)$ to denote the probability that $A$ occurs and $p(A\mid B)$ to denote the conditional probability of $A$ given event $B$.
We use $\mathbb{N}$, $\mathbb{Z}$, and $\mathbb{R}$ to denote the sets of natural numbers, integers, and real numbers, respectively, and define
$\mathbb{N}_0:=\{0\}\cup\mathbb{N}$. For a finite set $S$, we use $|S|$ to denote its cardinality,
and $S_1\setminus S_2$ denotes the \textcolor{black}{complement of $S_2$ in $S_1$.}
For any scalar $x\in\mathbb{R}$,
\begin{align*}
\lfloor x\rfloor:=\max\{n\in\mathbb{Z}\mid n\leq x\},\ \ 
\lceil x\rceil:=\min\{n\in\mathbb{Z}\mid n\geq x\},
\end{align*}
denote the floor and ceiling functions, respectively. We define
$x^{+}:=\max\{x,0\}$ as the positive part of~$x$.
Finally, $\mathrm{m}$~and~$\mathrm{s}$ denote 
\textcolor{black}{units of}
meters and
seconds, respectively.

\section{Problem Setup and Formulation}
\label{sec_problem_formulation}
We consider a population of mobile agents that  collectively select multiple sites and perform tasks at the selected sites. We use the terms \emph{sites} and \emph{tasks} interchangeably, and \emph{agents} and \emph{robots} interchangeably. Each agent interacts with nearby agents through a time-varying communication network and uses locally observed interaction information in its decision-making and allocation rules. 
The overall objective contains two coupled parts: \textcolor{black}{(i)} collectively identifying multiple preferred sites from a set of candidate sites and \textcolor{black}{(ii)} allocating agents among the selected sites according to their desired capacities. We first formulate this objective and then introduce three frameworks, $\mathcal M_0$, $\mathcal M_1$, and $\mathcal M_2$, which \textcolor{black}{model} collective decision-making and task allocation, contagious malicious behavior, and distributed defense, \textcolor{black}{respectively}. 
\begin{remark}
At the decision-making and task-allocation level, agents are modeled as point entities, and their physical size and collision-avoidance constraints are not explicitly included in the proposed framework. These low-level motion constraints are handled separately by the robot platform during implementation. 
\end{remark}


\subsection{Agents, sites, and communication network}
\label{Sec_agents_sites_commu}
Let $\mathcal{V}=\{1,\dots,N\}$  and $\mathcal{K}=\{1,\dots, n\}$ 
denote the sets of agents and candidate sites, respectively,  
where $N, n\in\mathbb{N}$ \textcolor{black}{and $N>n$}. Each site $j\in \mathcal{K}$ is characterized by a quality $q_j>0$, a desired capacity $C_j\in\mathbb{N}$, and a fixed physical location $\mathbf{p}_j\in\mathbb{R}^2$. \textcolor{black}{The desired capacity $C_j$ is the target number of agents assigned to perform the task associated with site~$j$.}


For each agent $i\in\mathcal{V}$, 
let $\mathbf x_i(t)\in\mathcal A\subseteq\mathbb R^2$ denote its position at time $t$, where $\mathcal A$ is a \textcolor{black}{nonempty, compact, and convex} workspace.
Agents communicate over a time-varying proximity graph $\mathcal{G}(t)=(\mathcal{V},\mathcal{E}(t))$, where \textcolor{black}{$i,\ell\in\mathcal{V}$ satisfy} 
$(i,\ell)\in\mathcal{E}(t)$ if and only if $||\mathbf{x}_i(t)-\mathbf{x}_{\ell}(t)||\leq R$, with $R>0$ denoting the homogeneous communication radius of the agents.
Hence, the neighbor set of agent $i$ \textcolor{black}{at time $t$} is
given by 
\begin{align}
\label{eq_d_I}
    \mathcal{N}_i(t)=\{\ell\in\mathcal{V}\setminus\{i\}  \mid  \|\mathbf{x}_i(t)-\mathbf{x}_\ell(t)\|\leq R\},
\end{align}
\textcolor{black}{which has} degree $d_i(t)=|\mathcal{N}_i(t)|$. 
Since the agents move within $\mathcal{A}$, both $\mathcal{G}(t)$ and $\mathcal{N}_i(t)$ may change over time.

\subsection{Best-$m$ Collective Decision and Task Allocation}
\label{Sec_best_m_deci_allocation}
The overall objective is to identify the $m$ sites with the highest qualities, where $1\le m<n$, and allocate agents among the selected sites according to their desired capacities. \textcolor{black}{We assume a strict quality separation between the $m$ highest-quality sites and the remaining sites, while allowing ties within either group.}
We denote the $m$ \textcolor{black}{selected} sites as $\mathcal{K}_m^*\subseteq\mathcal{K}$, where $|\mathcal{K}_m^*|=m$ and
\begin{align}
\label{eq_quality_separation}
\min_{g\in\mathcal{K}^*_m}q_g>\max_{b\in\mathcal{K}\setminus\mathcal{K}^*_m}q_b.
\end{align}
\textcolor{black}{Thus, the set} $\mathcal K_m^*$ is uniquely \textcolor{black}{determined} according to~\eqref{eq_quality_separation}.
The sites in $\mathcal{K}_m^*$ are referred to as \emph{desired sites}, whereas the remaining sites are referred to as \emph{common sites}.
In addition to identifying the correct best-$m$ set~${K}_m^*$, \textcolor{black}{the agents must allocate themselves among the selected sites according to desired capacity of each site.} 

Let $y_i(t)\in\{0,1\}$ denote the commitment status of agent~$i$ and  $k_i(t)\in\mathcal{K}\cup\{\perp\}$
denote the site to which agent~$i$ is committed \textcolor{black}{at time $t\geq0$}. The symbol $\perp$ denotes the uncommitted state. For each agent $i\in\mathcal{V}$, \textcolor{black}{at time $t\geq0$},
\begin{align*}
y_i(t)=
\begin{cases}
1 & \text{if agent $i$ is committed to \textcolor{black}{some} site $k_i(t)\in\mathcal{K}$}\\
0 & \text{if agent $i$ is uncommitted \textcolor{black}{so that} $k_i(t)=\perp$}.
\end{cases}
\end{align*}
The update
rules \textcolor{black}{for $y_i(t)$ and $k_i(t)$} are given in Section~\ref{sec_M0}.

For each site $j\in\mathcal{K}$, we define the number of agents committed to site~$j$ at time $t$ as
\begin{align}
\label{eq_global_commit}
    n_j(t) =\sum_{i\in\mathcal{V}}
\boldsymbol{1}\{y_i(t)=1, k_i(t)=j\}. 
\end{align}
The quantity $n_j(t)$ \textcolor{black}{is} the global number of agents committed to site~$j$ and is used to define the collective allocation objective. \textcolor{black}{Recall that $C_j$ denotes the desired capacity of site~$j$, specifying the target number of agents to be allocated to that site.}
\textcolor{black}{To allow some flexibility around the desired capacity~$C_j$ and avoid unnecessary reallocations caused by small deviations from this target, we define lower and upper allocation bounds as}
\begin{align}
\label{eq_cap_bounds} 
C^{\mathrm{low}}_j = \left\lfloor(1-\delta_C)  C_j \right\rfloor, \qquad C^{\mathrm{high}}_j = \left\lceil(1+\delta_C)  C_j \right\rceil,
\end{align}
where $\delta_C\in [0,1)$ determines the width of the admissible capacity band. \textcolor{black}{In reality, these bounds represent an acceptable range of agents assigned to each task, allowing some flexibility in the allocation while maintaining sufficient agents to perform the task.}
Let
$\mathcal K_m^*=\{j_1,\ldots,j_m\}$
denote the set of selected best-$m$ sites. For these sites, we collect the
numbers of committed agents into the allocation vector
\begin{align}
\mathbf n_m(t)=
\begin{bmatrix}
n_{j_1}(t) &
n_{j_2}(t) &
\cdots &
n_{j_m}(t)
\end{bmatrix}^{\top}
\in\mathbb N_0^m.
\label{eq:best_m_occupancy}
\end{align}
Further, we define the desired allocation set as
\begin{align}
\label{eq_desi_allocation_set}
\mathcal B^*
=
\left\{
\mathbf n_m\in\mathbb N_0^m
\mid
C_{j_\ell}^{\mathrm{low}}
\le n_{j_\ell}
\le C_{j_\ell}^{\mathrm{high}},
\quad
\ell=1,\ldots,m
\right\}.
\end{align}
Thus, the set $\mathcal B^*$ contains all allocations for which the number of agents assigned to each selected site lies within \textcolor{black}{the desired allocation bounds of the corresponding sites.}

The collective objective consists of two coupled parts. The swarm seeks to identify the correct best-$m$ set $\mathcal K_m^*$ while allocating agents among the selected sites such that the allocation vector $\mathbf n_m(t)$ lies in the desired allocation set $\mathcal B^*$. Agents are not required to be committed to the selected sites at all times. In particular, some agents may remain uncommitted when the available swarm size exceeds the allocation requirements of the selected sites, while agents may also be committed to other candidate sites as the  decision-making process evolves. In addition, we introduce Assumption~\ref{assum_N_Cj} that is consistent with multi-robot task-allocation formulations,
where the allocation problem is defined according to the available robots and the requirements of the tasks~\cite{korsah2013comprehensive}.

\begin{assumption}
\label{assum_N_Cj}
The swarm contains sufficient agents to satisfy the minimum allocation requirements of the desired sites, i.e.,
$N\geq \sum_{j\in\mathcal{K}_m^*} C_j^{\mathrm{low}}$.
\end{assumption}

\subsection{Problem formulation}
\textcolor{black}{The objective is to investigate how robot swarms can maintain collective decision-making and task allocation when the same local interactions that enable coordination also allow contagious malicious behavior to spread. To achieve this objective,}
we formulate three related problems that introduce 
collective decision-making and task allocation, contagious malicious behavior, and distributed
defense. All three problems consider the same agents, candidate sites, interaction
network, and collective objective defined in Sections~\ref{Sec_agents_sites_commu} and ~\ref{Sec_best_m_deci_allocation}. In particular, the swarm seeks to identify the correct best-$m$ set $\mathcal{K}_m^*$ and achieve an allocation in the desired allocation set $\mathcal{B}^*$ through local interactions. 


\subsubsection*{\textbf{Problem 1.} \textcolor{black}{Develop a model of }collective decision-making and task allocation without attacks ($\mathcal{M}_0$)} 
We first consider the system without malicious behavior. Each agent $i\in\mathcal V$ obtains information only from its local neighbor set
$\mathcal N_i(t)$ and uses local interactions to make its decision and
allocation choices. The objective of $\mathcal M_0$ is to develop interaction rules that promote identification of the correct best-$m$ set $\mathcal K_m^*$ and allocation of agents among the selected sites such that the allocation vector $\mathbf n_m(t)$ approaches the desired allocation
set $\mathcal B^*$. The model  integrates
collective selection of multiple sites with agent allocation among the selected sites according to their desired capacities.

\subsubsection*{\textbf{Problem 2.} \textcolor{black}{Develop a model of} contagious malicious behavior affecting collective decision-making and  allocation ($\mathcal{M}_1$)} We next extend $\mathcal M_0$ by introducing a malicious state that can
propagate through the same local interaction network $\mathcal G(t)$ used for collective decision-making and task allocation. An infected agent becomes a malicious participant and can modify its behavior to disrupt collective decision-making and task allocation. Unlike models with a fixed set of malicious agents, the malicious population in $\mathcal M_1$ changes dynamically as the malicious state spreads among interacting agents. The objective of
$\mathcal M_1$ is to model and characterize how contagious malicious behavior affects both the ability of the swarm to identify $\mathcal K_m^*$ and its
ability to \textcolor{black}{attain} an allocation in $\mathcal B^*$.

\subsubsection*{\textbf{Problem 3.} \textcolor{black}{Develop a model of} distributed defense against malicious influence and propagation ($\mathcal{M}_2$)}
Finally, we extend $\mathcal M_1$ by introducing distributed bio-inspired defense mechanisms against the contagious malicious behavior introduced in $\mathcal M_1$. The defense mechanisms use locally available information and are designed to address both
the influence of infected agents on collective behavior and the further propagation of the malicious state through local interactions. The objective
of $\mathcal M_2$ is to reduce both the influence and spread of contagious malicious behavior while maintaining the ability of the swarm to identify
the best-$m$ set $\mathcal K_m^*$ and \textcolor{black}{attain} an allocation in $\mathcal B^*$, thus, to improve the resilience of the swarm.

\section{Model $\mathcal{M}_0$: Collective best-$m$ decision-making and task allocation}
\label{sec_M0}
In this section, we introduce 
model $\mathcal M_0$ to address Problem~1.
The model integrates value-sensitive recruitment,
cross-inhibition, and local quorum sensing with commitment and release mechanisms.
The decision-making mechanisms are adapted from bio-inspired best-of-$n$ models
~\cite{seeley2004group,valentini2017best,
reina2017model,cai2022geometry,reina2023cross},
while the allocation mechanism regulates agent commitments among  sites.
The numerical implementation further includes limited population-level allocation adjustments, as described in Section~\ref{sec_allocation}.

\subsection{Agent states and available information}
\label{sec_information}
\textcolor{black}{Each agent maintains internal states to support collective decision-making and task allocation via local interactions. An agent may advocate a candidate site to affect the decisions of its neighbors and may commit to a site to perform the task. Advocacy lasts for a prescribed duration, while a refractory period temporarily prevents an agent from initiating new decisions following inhibition or release. In addition, each agent maintains local openness states that indicate which sites have received sufficient support from neighboring agents to be considered as open for allocation.}

For each agent $i\in\mathcal{V}$, the \emph{internal decision state} at time~$t$ is
\begin{align}
\label{eq_internal_state}
\chi_i(t) = \big( s_i(t), \tau_i(t), y_i(t), k_i(t), r_i(t), \mathbf{o}_i(t) \big),
\end{align}
where $\mathbf{o}_i(t)=(o_{ij}(t))_{j\in\mathcal K}$ stores the local
openness states of sites introduced in Section~\ref{sec_local_quorum_site}.
The advocacy state $s_i(t)\in\{0\}\cup\mathcal K$ specifies the site currently promoted by agent~$i$, where $s_i(t)=0$ means that the agent is not advocating any site.
The timer $\tau_i(t)\in\mathbb N_0$ denotes the remaining advocacy duration.
The commitment state $y_i(t)\in\{0,1\}$ and  the committed site~$k_i(t)\in\mathcal K\cup\{\perp\}$ are defined in Section~\ref{Sec_best_m_deci_allocation}. 
Finally,
$r_i(t)\in\mathbb N_0$ denotes the remaining refractory period after release or
inhibition. 
These states satisfy
\begin{align*}
 y_i(t)=1 &\;\Longrightarrow\; k_i(t)\in\mathcal K,
 \quad s_i(t)=0,\quad \tau_i(t)=0,\\ 
 \textnormal{and }
 y_i(t)=0 &\;\Longrightarrow\; k_i(t)=\perp.
\end{align*}
\textcolor{black}{Thus, advocacy and commitment are mutually exclusive states. An agent stops advocating once it commits to a site. An uncommitted agent can initiate a new advocacy or commitment process only when $r_i(t)=0$.}


Global quantities such as the
committed population $n_j(t)$ are used to define the
allocation objective, but are not directly observed by an individual
agent in the local rules. 
For site $j\in\mathcal K$, we define its local advocacy count observed by agent~$i$ \textcolor{black}{at time $t$} as
\begin{align}
\label{eq_local_ad_count}
    a_{ij}(t)
    =
    \sum_{\ell\in\mathcal{N}_i(t)}
    \boldsymbol{1}\{s_\ell(t)=j\}.
\end{align}
The corresponding local advocacy fraction is 
\begin{align}
\label{eq_local_ad_frac}
    \widehat{f}_{ij}(t)=\frac{a_{ij}(t)}{\max\{1,d_i(t)\}},
\end{align}
where $d_i(t)=|\mathcal{N}_i(t)|$ is defined in~\eqref{eq_d_I}. Thus, $\widehat f_{ij}(t)$ represents the fraction of agent $i$'s neighbors advocating site~$j$ at time~$t$, with the denominator chosen to avoid division by zero when the neighborhood is empty. 

We further define the locally observed number of agents committed to site~$j$ by agent~$i$ \textcolor{black}{at time $t$} as
\begin{align}
\label{eq_local_commit_count}
    c_{ij}(t)
    =
    \sum_{\ell\in\mathcal N_i(t)}
    \boldsymbol{1}\{y_\ell(t)=1,\ k_\ell(t)=j\}.
\end{align}
The quantity $c_{ij}(t)$ is a local occupancy signal rather than an estimate of the global committed population $n_j(t)$ defined
in~\eqref{eq_global_commit}. Since agent~$i$ does not directly observe $n_j(t)$, it uses $c_{ij}(t)$ to regulate its local commitment and release decisions, \textcolor{black}{which are described in}
Section~\ref{sec_allocation}.
Both advocating and committed agents contribute to the local support for a site~\cite{reina2017model}. Therefore,
we define the local support count  for site~$j\in\mathcal{K}$ observed by agent~$i\in\mathcal{V}$ \textcolor{black}{at time $t$} as 
\begin{align}
\label{eq_local_support}
\sigma_{ij}(t)=a_{ij}(t)+c_{ij}(t).    
\end{align}
Finally, we define \textcolor{black}{agent~$i$'s} local rival count for site~$j$ as the number of \textcolor{black}{agent~$i$'s neighbors} advocating for sites other than~$j$ \textcolor{black}{at time $t$}, given by
\begin{align}
\label{eq_rival_count}
    \nu_{ij}(t)=\sum_{\ell\in\mathcal{N}_i(t)}\boldsymbol{1}
\{s_\ell(t)\in\mathcal{K}\setminus\{j\}\}.
\end{align}
\textcolor{black}{The locally observed advocacy, occupancy, support, and rivalry counts from~\eqref{eq_local_ad_count}--\eqref{eq_rival_count}}
 give the information used by the decision-making and allocation mechanisms.
The corresponding recruitment, cross-inhibition, commitment, and  release mechanisms are introduced in the following sections.
\begin{assumption}
\label{assum_local_global}
The site attributes, including
the quality $q_j$ and desired capacity $C_j$, are available to each agent.
\end{assumption}

\subsection{Collective decision dynamics}
\label{sec_distributed_decision}
\subsubsection{Value-sensitive recruitment}
\label{sec_recruitment}
We adapt a value-sensitive recruitment mechanism from bio-inspired best-of-$n$ collective decision-making and agent-based models of honey nest-site selection~\cite{valentini2017best,reina2017model,list2009independence, march2024honeybee}. In this mechanism, 
site discovery depends on both an intrinsic site preference and the locally observed advocacy of neighboring agents. 
Let $\pi_j>0$ denote the preference associated with the quality of
site~$j\in\mathcal K$, where $\sum_{j\in\mathcal K}\pi_j=1$.
A site~$j$ with higher quality $q_j$ is assigned a larger preference~$\pi_j$. \textcolor{black}{Based on Assumption~\ref{assum_local_global}, $\pi_j$ is available to all agents.}
For agent~$i$, we define the recruitment evidence for site~$j$ as
\begin{align}
\label{eq_recuitment_agent_site}
    b_{ij}(t) = (1-\lambda)\pi_j +\lambda \widehat{f}_{ij}(t),
\end{align}
where $\lambda\in[0,1)$ determines the relative weight between the quality-based preference $\pi_j$ and the locally observed advocacy $\widehat f_{ij}(t)$ by agent $i$, \textcolor{black}{where $\widehat{f}_{ij}(t)$ is from~\eqref{eq_local_ad_frac}.} 

Then, the corresponding adoption probability for agent~$i$ to start advocating site~$j$ is
\begin{align}
\label{eq_adopt_pro}
   p^{\mathrm{adopt}}_{ij}(t)= \frac{b_{ij}(t)}
    {\sum_{\ell\in\mathcal{K}}b_{i\ell}(t)}.
\end{align}
If agent~$i$ adopts site~$j$ \textcolor{black}{at time $t$}, \textcolor{black}{then} it begins advocating that site \textcolor{black}{at time $t+1$}
and sets 
the advocacy duration according to 
\begin{align}
\label{eq_dance}
     s_i(t+1)=j,
    \
    \tau_i(t+1)=D(q_j),
\end{align}
where $D:\mathbb R_{>0}\rightarrow\mathbb N$ is a non-decreasing function of site quality. Thus, higher-quality sites generate advocacy signals at least as persistent as those of lower-quality sites. Without inhibition, the advocacy timer
$\tau_i(t)$ decreases over time. When the timer reaches zero, the agent stops advocating the site and returns to the non-advocating state.


\subsubsection{Cross-inhibition}
\label{sec_cross_inhibition}
Value-sensitive recruitment in Section~\ref{sec_recruitment} provides positive feedback toward candidate sites. 
Cross-inhibition introduces negative feedback between agents advocating competing sites, motivated by inhibitory stop signals observed in honeybee nest-site selection~\cite{seeley2012stop}
and subsequent cross-inhibition models~\cite{reina2017model,
reina2023cross}.
For an agent~$i$  that advocates site~$j$ \textcolor{black}{at time $t$}, we define  the local rival fraction  as
    $\varphi_{ij}(t) = \frac{\nu_{ij}(t)}{\max \{1, d_i(t)\}}$,
where $\nu_{ij}(t)$ is the local rival count for site~$j$, defined in~\eqref{eq_rival_count} as the number of neighbors of agent~$i$ advocating for sites other than~$j$, and $d_i(t)=|\mathcal{N}_i(t)|$ is the number of neighbors of agent~$i$, as defined in~\eqref{eq_d_I}.

We define the effective inhibition strength \textcolor{black}{at time~$t$} as 
\begin{align}
\label{eq_beta_eff}
    \beta^{\mathrm{eff}}_{ij}(t)=g_\beta\big(\beta,\varphi_{ij}(t)\big),
\end{align}
where $\beta\geq0$ is the baseline inhibition parameter and
$g_\beta:\mathbb R_{\geq0}\times[0,1]\rightarrow[0,1]$ 
\textcolor{black}{determines the effective inhibition strength based on $\beta$ and the local observed rival fraction. The function $g_\beta$}
is non-decreasing in both arguments. In addition, \textcolor{black}{the effective inhibition strength} satisfies $0\leq\beta^{\mathrm{eff}}_{ij}(t)\leq1$.

Assuming that each neighboring rival independently inhibits agent $i$
with probability $\beta_{ij}^{\mathrm{eff}}(t)$, the probability that none of the $\nu_{ij}(t)$ neighboring rivals inhibits agent~$i$ at time~$t$ is
$(1-\beta_{ij}^{\mathrm{eff}}(t))^{\nu_{ij}(t)}$.
Therefore, we define the probability that agent~$i$ stops advocating
site~$j$ \textcolor{black}{at time~$t$} as
\begin{align}
\label{eq_stop_adv}
p^{\mathrm{stop}}_{ij}(t)=1-\left(1-\beta_{ij}^{\mathrm{eff}}(t)\right)^{\nu_{ij}(t)}.
\end{align}
Thus, \textcolor{black}{a} stronger locally observed rivalry increases the tendency of agent~$i$ to stop advocating its current site. If inhibition occurs, the advocacy state $s_i(t)$ and timer $\tau_i(t)$ are reset, and agent~$i$ enters a refractory period before beginning a new advocacy process.

\subsubsection{Local quorum and actionable sites}
\label{sec_local_quorum_site}
Recruitment and cross-inhibition determine how local support evolves among candidate sites. A site becomes locally open for agent~$i$ \textcolor{black}{when its locally observed support reaches a prescribed opening threshold.} The locally open sites are then
ordered by their qualities, and at most $m$ sites are retained in the actionable set. This mechanism is adapted from collective decision-making in biological groups and robot swarms~\cite{seeley2004group,cai2022geometry}. Different from the conventional single-winner best-of-$n$ setting, we allow multiple sites to become locally open and retain up to $m$ sites for allocation.

Recall from~\eqref{eq_internal_state},
for agent $i\in\mathcal V$ and site $j\in\mathcal K$, we use $o_{ij}(t)\in\{0,1\}$ to indicate whether agent~$i$ currently treats
site~$j$ as locally open, where $o_{ij}(t)=1$ means that site~$j$ is locally open to agent~$i$, and $o_{ij}(t)=0$ means that site~$j$ is
locally closed to agent~$i$. Each site has \textcolor{black}{two quorum thresholds, i.e.,} an opening threshold $Q_j^{\mathrm{start}}$ and a closing threshold $Q_j^{\mathrm{stop}}$, satisfying 
$Q_j^{\mathrm{stop}} < Q_j^{\mathrm{start}}$.
The opening  threshold  $Q_j^{\mathrm{start}}$ specifies the minimum locally observed support required to open site~$j$,  while the closing threshold $Q_j^{\mathrm{stop}}$ specifies the support level at or below which the site becomes locally closed.

Starting from $o_{ij}(0)=0$, the openness state \textcolor{black}{at time~$t+1$} evolves according to \textcolor{black}{the locally observed number of supporters at time $t$, given by}
\begin{align}
\label{eq_open_state}
o_{ij}(t+1) =
\begin{cases}
1
& \sigma_{ij}(t)\geq Q_j^{\mathrm{start}}\\
0
& \sigma_{ij}(t)\leq Q_j^{\mathrm{stop}}\\
o_{ij}(t)
& \text{otherwise}.
\end{cases}
\end{align}
Thus, site~$j$ becomes locally open for agent~$i$ \textcolor{black}{at the next time step} when the locally observed number of supporters $\sigma_{ij}(t)$ in~\eqref{eq_local_support}, including both advocating and committed
neighbors, reaches $Q_j^{\mathrm{start}}$ at time~$t$. The two thresholds introduce
hysteresis and reduce repeated switching between the open and closed
states when the observed support counts remains \textcolor{black}{between the two} quorum thresholds.

\textcolor{black}{Based on the local support observed at time $t$, agent~$i$ updates its local openness states and constructs its locally open set {at time $t+1$} as}
$\mathcal{O}_i(t+1)=\{j\in\mathcal{K}\mid o_{ij}(t+1)=1\}$.
Motivated by honeybee nest-site recruitment,
where scout bees assess candidate sites and
advertise their qualities through waggle dances whose persistence depends on the assessed site quality~\cite{seeley2006group,seeley2008sensory},
we assume that agents have access to the
site attributes given in Assumption~\ref{assum_local_global}.
However, whether a site becomes locally open
depends on the support observed through
local interactions. 
\textcolor{black}{Therefore, after forming~$\mathcal O_i(t+1)$, agent~$i$ selects at most the $m$
  sites of the highest quality from $\mathcal O_i(t+1)$ to form its actionable set $\Omega_i(t+1)$ at time $t+1$, where}
\begin{align*}
\Omega_i(t+1)\subseteq\mathcal O_i(t+1), \
|\Omega_i(t+1)|
=
\min\{m,|\mathcal O_i(t+1)|\}.
\end{align*}
\textcolor{black}{Thus, each agent considers at most~$m$ locally open sites for allocation, consistent with the best-$m$ selection objective.}
The site qualities may include repeated values, but there is a strict quality separation between the desired set $\mathcal K_m^*$ and the remaining sites based on~\eqref{eq_quality_separation}. When locally open sites have the same quality, local support counts are used to break ties, followed by the site index if needed.

\begin{remark}
The model evolves in discrete time. At each time step, agents compute local information
from their current neighbors. 
Based on the locally observed support~$\sigma_{ij}(t)$, agents update their site openness states to $o_{ij}(t+1)$ and construct the actionable sets $\Omega_i(t+1)$. 
The updated actionable sets are used for commitment, followed by recruitment,
cross-inhibition, and release. These mechanisms are applied sequentially, and the resulting
internal decision states are carried forward to the next time step.    
\end{remark}


\subsection{Capacity-aware allocation mechanism}
\label{sec_allocation}
Once sites become actionable, agents that are not yet committed, including agents currently advocating a site, use the locally observed occupancy (commitment counts) to determine whether to commit to a site in their actionable set. Committed agents use the same local information to determine whether to release from their current site. This soft-band mechanism is motivated by swarm task-allocation methods that use response thresholds, where individual transition probabilities depend on locally observed task demand or occupancy information~\cite{lee2019adaptive,pang2017self}.
Thus, we extend this idea to couple the best-$m$ decision process with
capacity-aware allocation among the locally actionable sites. Existing multi-robot task-allocation studies distribute robots among
tasks specified in advance~\cite{korsah2013comprehensive,mayya2021resilient}, whereas in our framework agents are allocated among sites that become
locally actionable through the best-$m$ collective decision-making process in Section~\ref{sec_distributed_decision}.

According to~\eqref{eq_cap_bounds}, $C_j^{\mathrm{low}}$ and
$C_j^{\mathrm{high}}$ define the desired occupancy band for site
$j\in\mathcal K$. For \textcolor{black}{ease of notation}, let
$L_j=C_j^{\mathrm{low}}$ and $H_j=C_j^{\mathrm{high}}$.
An agent with $y_i(t)=0$ and $r_i(t)=0$ is eligible for commitment,
which includes both nonadvocating agents with $s_i(t)=0$ and agents
currently advocating a site with $s_i(t)\in\mathcal K$. An advocating agent~$i$ may commit to any actionable
site $j\in\Omega_i(t+1)$, which need not be the site it is currently advocating.

\begin{remark}
In the local allocation rule, $L_j$ and $H_j$ are used as soft occupancy thresholds against which agent~$i$ compares its locally observed occupancy $c_{ij}(t)$ \textcolor{black}{from~\eqref{eq_local_commit_count}}. Since $c_{ij}(t)$ is a local signal, this comparison provides local allocation feedback rather than a direct
measurement of whether the global occupancy $n_j(t)$ lies in the desired allocation band.
\end{remark}

Motivated by local allocation mechanisms using \textcolor{black}{response thresholds~\cite{pang2017self,lee2019adaptive},} we define a soft occupancy band and construct a commitment probability that decreases as the locally observed occupancy approaches the upper
threshold. For an agent~$i$ eligible for commitment and an actionable site~$j\in\Omega_i(t+1)$, we define the local soft-band commitment probability at time~$t$ as
\begin{align}
\label{eq_commit_prob}
p^{\mathrm{com}}_{ij}(t)
=
\begin{cases}
1
& c_{ij}(t)<L_j\\
\left(
\displaystyle
\frac{H_j-c_{ij}(t)}
{H_j-L_j}
\right)^{\alpha_c}
& L_j\leq c_{ij}(t)<H_j\\
0
& c_{ij}(t)\geq H_j,
\end{cases}
\end{align}
where $\alpha_c>0$ controls how quickly commitment decreases within the occupancy band. Thus, a site that appears locally underfilled receives the strongest commitment pressure. Within the band $[L_j,H_j)$, the probability of additional commitment decreases as
the locally observed occupancy $c_{ij}(t)$ approaches the upper bound. No additional commitment is generated by the local soft-band
rule when the locally observed occupancy reaches or exceeds $H_j$. 



When several sites are actionable, agent~$i$ considers them according to the quality ranking used to construct~$\Omega_i(t+1)$. For each site,
the corresponding commitment probability is evaluated in sequence until a commitment occurs or all actionable sites have been considered. Thus, agent~$i$ can commit to at most one site during each time step. If agent~$i$ commits to site $j\in\Omega_i(t+1)$, its internal state becomes
\begin{align*} 
y_i(t+1)&=1, & k_i(t+1)&=j, & s_i(t+1)&=0, & \tau_i(t+1)&=0. 
\end{align*} 
Thus, commitment terminates any ongoing advocacy. Once committed, an agent remains committed to its site unless a release event occurs.

For an agent $i\in\mathcal V$ committed to site~$j$, we define the local occupancy surplus at time~$t$ as $\delta^+_{ij}(t)=\max\{c_{ij}(t)-H_j,0\}$.
We define the probability that agent~$i$ releases its commitment to site~$j$ at time~$t$ as
\begin{align}
\label{eq_release_prob}
    p^{\mathrm{rel}}_{ij}(t)=
    g_{\mathrm{rel}}\big(
    \delta^+_{ij}(t)\big),
\end{align}
where $g_{\mathrm{rel}}:\mathbb{R}_{\geq0}\rightarrow[0,1]$ is
non-decreasing and satisfies $g_{\mathrm{rel}}(0)=0$.
Thus, release is inactive when the locally observed occupancy of agent~$i$ does not exceed $H_j$, and becomes more likely as the local occupancy surplus increases. If release occurs \textcolor{black}{at time~$t$, then} agent~$i$ becomes uncommitted and enters a refractory  at time~$t+1$, i.e.,
$y_i(t+1)=0$, $k_i(t+1)=\perp$, and  $r_i(t+1)=R_{\mathrm{rel}}$,
where $R_{\mathrm{rel}}\in\mathbb N$ denotes the prescribed refractory duration following release.  At last,
\textcolor{black}{we summarize the  decision-making and task allocation procedure of~$\mathcal{M}_0$ in Algorithm~\ref{alg:M0}. At each time step, agents first update their local information and actionable sets, followed by commitment, recruitment, cross-inhibition, and release. The resulting internal states are carried forward to the next time step.}
\begin{algorithm}[t]
\caption{Collective decision-making and allocation ($\mathcal M_0$)}
\label{alg:M0}
\begin{algorithmic}[1]
\REQUIRE Agent states $\{\chi_i(t)\}_{i\in\mathcal V}$,
positions $\{\mathbf x_i(t)\}_{i\in\mathcal V}$,
and site attributes
\ENSURE Updated agent states and positions at $t+1$

\STATE \textbf{Local information and quorum sensing}
\FOR{each agent $i\in\mathcal V$}
    \STATE Determine $\mathcal N_i(t)$ using \eqref{eq_d_I}.
    \STATE Compute local advocacy, occupancy, support,
    and rivalry using \eqref{eq_local_ad_count}--%
    \eqref{eq_rival_count}.
    \STATE Update $o_{ij}(t+1)$ using \eqref{eq_open_state}.
    \STATE Construct $\mathcal O_i(t+1)$ and select the
    top-$m$ sites to form $\Omega_i(t+1)$.
\ENDFOR

\STATE \textbf{Commitment}
\FOR{each agent $i$ with $y_i(t)=0$ and $r_i(t)=0$}
    \FOR{each $j\in\Omega_i(t+1)$ in quality order}
        \STATE Commit to $j$ with probability
        $p_{ij}^{\mathrm{com}}(t)$ in \eqref{eq_commit_prob}.
        \IF{commitment occurs}
            \STATE Set $y_i(t+1)=1$, $k_i(t+1)=j$,
            $s_i(t+1)=0$, $\tau_i(t+1)=0$.
            \STATE \textbf{break}
        \ENDIF
    \ENDFOR
\ENDFOR

\STATE \textbf{Recruitment}
\FOR{each available agent $i$ not newly committed}
    \IF{$y_i=0$, $s_i=0$, and $r_i=0$}
        \STATE Sample site $j\in\mathcal K$ according to
        $p_{ij}^{\mathrm{adopt}}(t)$ in \eqref{eq_adopt_pro}.
        \STATE Set $s_i(t+1)=j$ and
        $\tau_i(t+1)=D(q_j)$ using \eqref{eq_dance}.
    \ENDIF
\ENDFOR

\STATE \textbf{Cross-inhibition}
\FOR{each agent $i$ advocating site $j$}
    \STATE Stop advocacy with probability
    $p_{ij}^{\mathrm{stop}}(t)$ in \eqref{eq_stop_adv}.
    \IF{inhibition occurs}
        \STATE Set $s_i(t+1)=0$ and $\tau_i(t+1)=0$.
        \STATE Initiate a refractory period.
    \ENDIF
\ENDFOR

\STATE \textbf{Release}
\FOR{each agent $i$ committed to site $j$}
    \STATE Release with probability
    $p_{ij}^{\mathrm{rel}}(t)$ in \eqref{eq_release_prob}.
    \IF{release occurs}
        \STATE Set $y_i(t+1)=0$, $k_i(t+1)=\perp$,
        $r_i(t+1)=R_{\mathrm{rel}}$.
    \ENDIF
\ENDFOR

\STATE Update remaining advocacy and refractory timers.
\STATE Update agent positions according to baseline motion.
\end{algorithmic}
\end{algorithm}

\subsection{Analytical properties of $\mathcal{M}_0$}
\label{Sec_Analytical_M_0}
We next analyze the local properties of the model~$\mathcal{M}_0$. First, we quantify the reliability with which local recruitment preserves the population-level recruitment ordering between desired and common sites introduced in Section~\ref{sec_recruitment}.
Second, we characterize the reliability of the local quorum-based
best-$m$ selection introduced in Section~\ref{sec_local_quorum_site}. Third, we analyze the negative feedback induced by cross-inhibition in
Section~\ref{sec_cross_inhibition}. Finally, we characterize the local
feedback generated by the soft-band allocation mechanism in Section~\ref{sec_allocation}.


\subsubsection{Reliability of local recruitment}
\label{sec_rel_local_recruitment}
The recruitment rules defined in~\eqref{eq_recuitment_agent_site} and \eqref{eq_adopt_pro} depend on the local advocacy  
fraction $\widehat{f}_{ij}(t)$ in~\eqref{eq_local_ad_frac},
which is 
computed from a finite neighbor set.
We first quantify when 
value-sensitive recruitment in Section~\ref{sec_recruitment} preserves the population-level recruitment ordering between
desired and common sites.

For site $j\in\mathcal K$, we define the fraction of agents in the
population advocating site~$j$ as
\begin{align}
\label{eq_global_advo}
    f_j(t) = \frac{1}{N}
    \sum_{\ell\in\mathcal{V}}
    \boldsymbol{1}\{s_\ell(t)=j\}.
\end{align}
The global quantities $f_j(t)$ are  only for analysis and are not
assumed to be available to individual agents. \textcolor{black}{Let~$\boldsymbol{\chi}(t)=(\chi_1(t),\dots,\chi_N(t))$ denote the population state that collects the internal decision states of all agents at time~$t$.} 
\begin{assumption}
\label{Assum_local_sampling}
Conditional on the population state $\boldsymbol{\chi}(t)$ at time~$t$ and $d_i(t)=d>0$, the internal decision states of the~$d$
neighbors of agent~$i$ in~\eqref{eq_internal_state} are independent samples from the
agent population at time $t$.
\end{assumption}
\begin{remark}
Assumption~\ref{Assum_local_sampling} provides a well-mixed approximation of the time-varying proximity network $\mathcal G(t)$ for the analytical results, rather than an additional agent decision rule.
Although agents may have different internal states, the approximation treats the states observed in a local neighborhood as independent samples from the population. 
\textcolor{black}{For Propositions~\ref{prop_recruit_reliability} and~\ref{prop_quorum_reliability}, the population state at time~$t$ is treated as fixed when evaluating conditional probabilities and expectations, even when only $d_i(t)=d$ is explicitly included in the conditioning.}  
\end{remark}
Under Assumption~\ref{Assum_local_sampling}, for $d>0$, \textcolor{black}{we have}
\begin{align}
\label{eq_assum_1}
&\mathbb{E}[\widehat{f}_{ij}(t) \mid d_i(t)=d]  \nonumber\\
&=\frac{1}{d}\sum_{\ell\in\mathcal{N}_i(t)}\mathbb{E}[\boldsymbol{1}\{s_{\ell}(t)=j\}\mid d_i(t)=d]=f_j(t).
\end{align}
Thus, under Assumption~\ref{Assum_local_sampling}, the local advocacy fraction observed by agent~$i$ is an unbiased estimate of the global advocacy fraction in~\eqref{eq_global_advo}.

Consider a desired site $g\in\mathcal K_m^*$ and a common site
$b\in\mathcal K\setminus\mathcal K_m^*$. Based on
\eqref{eq_recuitment_agent_site}, we define the population-level
recruitment margin between sites $g$ and $b$ as
\begin{align}
\label{eq_Delta_gb}
    \Delta_{gb}(t) = (1-\lambda)(\pi_g-\pi_b)+\lambda(f_g(t)-f_b(t)). 
\end{align}
Thus, $\Delta_{gb}(t)>0$ means that the population-level recruitment
evidence at time~$t$ 
favors the desired site~$g$ over the common site~$b$. 
The minimum recruitment margin at time~$t$ is 
$\underline{\Delta}(t)
=\min_{\substack{
g\in\mathcal K_m^*,
b\in\mathcal K\setminus\mathcal K_m^*
}}\Delta_{gb}(t)$.   
For agent $i\in\mathcal{V}$, we define an indicator for incorrect recruitment ordering as
$\varepsilon_i(t)
=
\mathbf{1}
\left\{
\exists\,
g\in\mathcal K_m^*,\;
b\in\mathcal K\setminus\mathcal K_m^*
:
p^{\mathrm{adopt}}_{ig}(t)
\leq
p^{\mathrm{adopt}}_{ib}(t)
\right\}.$
Thus, $\varepsilon_i(t)=1$ if agent~$i$ assigns a common site an adoption probability at least as large as that of a desired site.

\begin{proposition}
\label{prop_recruit_reliability}
Suppose Assumptions~\ref{assum_N_Cj}-\ref{Assum_local_sampling} holds, $\lambda>0$, and
$\underline{\Delta}(t)>0$. Then, conditional on $d_i(t)=d>0$, \textcolor{black}{we have}
$p(\varepsilon_i(t)=1  \mid  d_i(t)=d) \leq m (n-m) \exp\left(-\frac{d\underline{\Delta}^2(t)}{2\lambda^2}\right)$.
\end{proposition}
\begin{proof}
See~\ref{sec_append_prop_recruit_reliability} in the Supporting Information.    
\end{proof}
Proposition~\ref{prop_recruit_reliability} \textcolor{black}{provides a sufficient neighborhood size for preserving} the population-level recruitment ordering between desired and common sites.
For a prescribed error tolerance $\epsilon\in(0,1)$,
it is sufficient to have
$d\geq\frac{2\lambda^2}{\underline{\Delta}^2(t)}
\log\left(\frac{m(n-m)}{\epsilon}\right)$
to ensure that
$p(\varepsilon_i(t)=1\mid d_i(t)=d)\leq\epsilon$.
Thus, a smaller recruitment margin requires a larger neighborhood to obtain the same local recruitment reliability. Proposition~\ref{prop_recruit_reliability} relies on Assumption~\ref{Assum_local_sampling}, which treats neighboring agents as independent samples from the population, and provides a local probabilistic guarantee rather than an exact convergence result for the swarm.
\subsubsection{Reliability of local quorum selection}
\label{sec_rel_local_quorum}
We next analyze whether the local quorum
and shortlisting process based on
$\sigma_{ij}(t)$ allows agent~$i$
to reliably recover the desired best-$m$
set $\mathcal K_m^*$ through
$\Omega_i(t+1)$.
We define the fraction of agents in the population supporting site
$j\in\mathcal K$, either through advocacy or commitment, as 
\begin{equation}
\label{eq_h_j}
\begin{aligned}
h_j(t)
&=\frac{1}{N}\sum_{\ell\in\mathcal{V}}
\bigl(\boldsymbol{1}\{s_\ell(t)=j\} \\
&\qquad {}+\boldsymbol{1}\{y_\ell(t)=1,\;k_\ell(t)=j\}\bigr).
\end{aligned}
\end{equation}
Since an agent cannot simultaneously be in the advocating and committed states, each agent contributes at most one unit of support to~\eqref{eq_h_j}.

Under Assumption~\ref{Assum_local_sampling}, the expected local support count of site~$j$ observed by agent~$i$, conditional on $d_i(t)=d$, is
$\mathbb{E}[\sigma_{ij}(t)  \mid  d_i(t)=d ]=d h_j(t)$,    
where $\sigma_{ij}(t)$ is the local support count of site~$j$ observed by agent~$i$ \textcolor{black}{from}~\eqref{eq_local_support}.
Recall that for a desired site $g\in\mathcal{K}_m^*$, 
we define the local opening threshold (open quorum threshold) of the site
$Q_g^{\mathrm{start}}$ in Section~\ref{sec_local_quorum_site}.
Then, we define the normalized quorum margin for the desired site $g$ \textcolor{black}{at time~$t$} as
\begin{align}
\label{eq_normalized_quorum_margin}
\eta_g(t)=h_g(t)-\frac{Q_g^{\mathrm{start}}}{d}.    
\end{align}
A positive quorum margin $\eta_g(t)>0$ means that 
$\mathbb{E}[\sigma_{ig}(t)\mid d_i(t)=d]>Q_g^{\mathrm{start}}$, i.e., the expected local support count for the desired site~$g$
exceeds its opening threshold.
In addition,
we define the event that the \textcolor{black}{actionable set constructed}
by agent~$i$ at time~$t+1$ does not match the desired best-$m$ set at time~$t+1$ as
$\mathcal{Q}_i(t+1)=\{\Omega_i(t+1)\neq \mathcal{K}_m^*\}$.
\begin{proposition}
\label{prop_quorum_reliability}
Suppose Assumptions~\ref{assum_N_Cj}-\ref{Assum_local_sampling} holds and $\eta_g(t)>0$ for all $g\in\mathcal{K}^*_m$. Then, conditional on $d_i(t)=d>0$,
$p(\mathcal{Q}_i(t+1)  \mid  d_i(t)=d)\leq \sum_{g\in \mathcal{K}_m^*}\exp (-2d\eta^2_g(t))$. 
If there exists $\eta>0$ such that $\eta_g(t)\geq\eta$ for all $g\in\mathcal{K}^*_m$, then
 $p(\mathcal{Q}_i(t+1)  \mid  d_i(t)=d)\leq m\exp (-2d\eta^2)$.    
\end{proposition}
\begin{proof}
See~\ref{Appen_proof_prop_quorum_reliability} in the Supporting Information.
\end{proof}
Proposition~\ref{prop_quorum_reliability} shows that the reliability of the local quorum-based selection depends on the neighborhood size~$d$ and the support margin $\eta_g(t)=h_g(t)-\frac{Q^{\mathrm{start}}_g}{d}$. A larger positive margin results in a smaller upper bound on the probability that local sampling causes a desired site to fall below its
quorum threshold. For a fixed positive margin, the bound also decreases as the neighborhood size increases.
As with Proposition~\ref{prop_recruit_reliability},
Proposition~\ref{prop_quorum_reliability} relies on the well-mixed approximation in Assumption~\ref{Assum_local_sampling}.

\subsubsection{Effect of cross-inhibition}
\label{sec_effect_of_cross_inhibition}
We next characterize the negative feedback generated by
cross-inhibition. Unlike the results in Sections~\ref{sec_rel_local_recruitment} and~\ref{sec_rel_local_quorum}, the effect of cross-inhibition follows directly from the local update rule and does not require Assumption~\ref{Assum_local_sampling}. 

\begin{lemma}
\label{Lem_inhibition}
Under Assumptions~\ref{assum_N_Cj} and~\ref{assum_local_global},
for a fixed agent ${i\in\mathcal{V}}$, site $j\in\mathcal{K}$, and  neighborhood size $d_i(t)$, the probability that agent~$i$ stops advocating site~$j$, $p^{\mathrm{stop}}_{ij}(t)$ in~\eqref{eq_stop_adv}, is non-decreasing in both the number of local rivals $\nu_{ij}(t)$ given in~\eqref{eq_rival_count} and the baseline inhibition parameter~$\beta$ given in~\eqref{eq_beta_eff}.
\end{lemma}
\begin{proof}
See~\ref{Appen_proof_Lem_inhibition}  in the Supporting Information.
\end{proof}

Lemma~\ref{Lem_inhibition} shows that stronger local competition, either through more rival advocates~$\nu_{ij}$ or a larger \textcolor{black}{baseline} inhibition strength~$\beta$, cannot decrease the probability that an agent
stops advocating its current site. Thus, cross-inhibition provides local negative feedback against competing advocacy.

\subsubsection{Local Feedback of the Soft-Band Allocation Mechanism}
We finally characterize how the commitment and release probabilities in Section~\ref{sec_allocation} depend on
the locally observed occupancy $c_{ij}(t)$.
\begin{lemma}
\label{lem:allocation_feedback}
\textcolor{black}{Under Assumptions~\ref{assum_N_Cj} and~\ref{assum_local_global}, at time~$t$,} consider an agent $i\in\mathcal V$ that can commit to an actionable site
$j\in\Omega_i(t+1)$, \textcolor{black}{where the actionable set is constructed using local observations at time~$t$.} Suppose $\alpha_c>0$ and
$g_{\mathrm{rel}}(z)>0$ for all $z>0$. Then, based on the
commitment rule in~\eqref{eq_commit_prob},
$p^{\mathrm{com}}_{ij}(t)$ is non-increasing with respect to the local
occupancy $c_{ij}(t)$. In particular,
$p^{\mathrm{com}}_{ij}(t)=1
\quad \textnormal{if } c_{ij}(t)<L_j$,
and
$p^{\mathrm{com}}_{ij}(t)=0
\quad \textnormal{if } c_{ij}(t)\geq H_j$.
For an agent~$i$ committed to site~$j$, based on the release rule
in~\eqref{eq_release_prob},
$p^{\mathrm{rel}}_{ij}(t)=0$ when the locally observed occupancy
$c_{ij}(t)\leq H_j$ and is non-decreasing with respect to
$c_{ij}(t)$ when $c_{ij}(t)>H_j$.
\end{lemma}
\begin{proof}
See~\ref{Appen_proof_Lemma_allocation_feedback}  in the Supporting Information.
\end{proof}

Lemma~\ref{lem:allocation_feedback} shows that the soft-band allocation mechanism provides local negative feedback based on the local occupancy of sites
observed by each agent. 
As the locally observed occupancy increases, the commitment probability does not increase, while the release probability becomes positive when the occupancy exceeds $H_j$. This result characterizes the local feedback of the allocation mechanism but does not guarantee
convergence of the global occupancy $n_j(t)$ to the desired capacity band.

\section{Contagious Malicious Behavior: Model $\mathcal{M}_1$}
\label{sec_M1}
We next extend the collective decision and allocation model $\mathcal{M}_0$ by integrating a contagious malicious state for each agent. The same local interaction network that supports recruitment,
cross-inhibition, quorum sensing, and allocation in~$\mathcal M_0$ also provides a pathway for the malicious state to propagate through the swarm. An initially infected agent may infect neighboring agents, which subsequently become both carriers of the malicious state and
malicious participants in the collective process. Model $\mathcal M_1$ therefore combines local contagious spreading with behavioral modifications that disrupt the mechanisms
of $\mathcal M_0$.
\subsection{Transmission dynamics}
\label{sec_trans_dynamics}
For each agent~$i\in\mathcal{V}$, in addition to the internal decision state $\chi_i(t)$ defined in~\eqref{eq_internal_state}, 
we introduce an infection state
$z_i(t)\in\{S,I,R\}$,   
where $S$, $I$, and $R$ denote susceptible, infected, and recovered states, respectively.  A susceptible agent can become infected through interactions with infected agents. An infected agent can transition to the recovered state through its own anti-malware software.
An infected agent~$i$ is considered malicious while $z_i(t)=I$.
We define  
$\mathcal{I}(t)=\{i\in\mathcal{V} \mid z_i(t)=I\}$
as the set of infected agents~\textcolor{black}{at time~$t$}.
The corresponding fraction of infected agents is $\iota(t)=\frac{|\mathcal{I}(t)|}{N}$.

Transmission happens on the same time-varying graph $\mathcal{G}(t)$ used for the collective decision and allocation dynamics in~$\mathcal{M}_0$.
For a susceptible agent $i\in\mathcal{V}$ with $z_i(t)=S$, we define the number of infected neighbors at time~$t$ as 
\begin{align}
\label{eq_infected_neighbors}
k^I_i(t)=\sum_{\ell\in\mathcal{N}_i(t)}\boldsymbol{1}\{z_{\ell}(t)=I\}.    
\end{align} 
Let $\beta_I\in[0,1]$ denote the  transmission probability per contact. Assuming independent transmission attempts from the $k_i^I(t)$ infected neighbors, the probability that agent~$i$ receives no successful transmission is $(1-\beta_I)^{k^I_i(t)}$~\cite{koher2019contact}. 
For a susceptible agent~$i$, \textcolor{black}{the probability of infection at time~$t$ is}
\begin{align}
\label{eq_sir_beta}
    p^{\mathrm{inf}}_i(t) = 1-(1-\beta_I)^{k^I_i(t)}.
\end{align}
The transmission probability $p_i^{\mathrm{inf}}(t)$ is
non-decreasing in both the transmission parameter $\beta_I$ and
the number of infected neighbors $k_i^I(t)$. In addition,
at each time~$t$, an infected agent independently recovers with probability 
\begin{align}
\label{eq_sir_gamma}
p^{\mathrm{rec}}_i(t)=\gamma_I,    
\end{align}
where $\gamma_I \in [0,1]$ denotes the
recovery probability per time step. 
The recovery process models the effect of onboard anti-malware software, after which the recovered agent is immune to reinfection. After recovery, the agent enters state~$R$ and is no longer treated as
malicious. Recovered agents follow the  decision and allocation rules given by
$\mathcal M_0$.
\begin{remark}
\label{remark_infection_update}
At each time step, 
\textcolor{black}{agents first update their infection states based on the transmission and recovery mechanisms in~\eqref{eq_sir_beta} and~\eqref{eq_sir_gamma}. The updated infection states are then
used in the subsequent collective decision-making and
allocation mechanisms. Thus, agents that become infected
during the infection update can exhibit malicious behavior
during the same time step.}
\end{remark}
\subsection{Malicious agent behaviors}
Let $\mathcal{K}^{-}\subseteq\mathcal{K} \setminus \mathcal{K}^*_m$ denote a set of \emph{undesired sites} that may be promoted by malicious agents.
Each potentially malicious agent $i$ is assigned a target site
$b_i\in\mathcal{K}^{-}$. When $z_i(t)=I$, the behavior of agent $i$ is modified via the enabled attack mechanisms. \textcolor{black}{The infection state used to determine malicious
behavior is the updated state obtained from the infection and recovery mechanisms earlier in the same time step,
as described in Remark~\ref{remark_infection_update}.}
We consider two complementary bio-inspired malicious behaviors that affect different stages of $\mathcal M_0$. The zealot attack primarily targets the collective decision  by persistently promoting an
undesired site, while the starvation attack targets the allocation process by forcing infected agents to abandon desired sites.

\subsubsection{Zealot attack}
\label{sec_zealot_attack}
The zealot attack targets the recruitment mechanism~\cite{reina2023cross,canciani2019keep}. Biologically, this behavior represents an infection that changes the signaling behavior of an individual while allowing it to continue interacting with nearby agents. Therefore, the infected agent continues to participate in the collective decision process, but persistently promotes an undesirable alternative~\cite{de2020zealots}.

Recall from~\eqref{eq_adopt_pro} that $p^{\mathrm{adopt}}_{ij}$ denotes the adoption probability for agent~$i$
to start advocating site~$j$. 
However, an infected and uncommitted agent $i\in\mathcal{V}$ advocates its
assigned undesired site $b_i\in\mathcal{K}^{-}$. Specifically, if $z_i(t)=I$, $y_i(t)=0$, $s_i(t)=0$, and $r_i(t)=0$,
then its advocacy state and duration are updated as
\begin{align}
    s_i(t+1)= b_i,\quad \tau_i(t+1) =
    \left\lceil \kappa_ZD(q_{b_i}) \right\rceil,
    \label{eq_zealot}
\end{align}
where $\kappa_Z>1$ scales the advocacy duration relative to the 
duration $D(q_{b_i})$ based on site quality from~\eqref{eq_dance}. 
Therefore, the zealot, i.e., the infected agent, generates a more persistent advocacy signal for its assigned undesired site.

This persistent advocacy directly affects the local information associated with site~$b_i$ observed by neighboring agents. For a neighboring agent~$\ell$ of an infected agent~$i$, the zealot
contributes to the local advocacy count $a_{\ell b_i}(t)$ for site~$b_i$ observed by agent~$\ell$, as defined in~\eqref{eq_local_ad_count}.
Therefore, it also increases the local advocacy fraction for site~$b_i$ computed by agent~$\ell$, i.e., $\widehat f_{\ell b_i}(t)$ in~\eqref{eq_local_ad_frac}. 
Moreover, since advocacy also contributes to the local support count~$\sigma_{\ell b_i}(t)$ in~\eqref{eq_local_support}, the zealot can increase the locally observed support used by the quorum mechanism in~\eqref{eq_open_state}.

In addition, an infected agent~$i$ is not affected by cross-inhibition given in~Section~\ref{sec_cross_inhibition} while advocating its undesired site~$b_i$. In particular, 
the zealot sets $p_{ib_i}^{\mathrm{stop}}(t)=0$ in~\eqref{eq_stop_adv}.
Thus, competing advocacy does not cause the zealot agent~$i$ to stop promoting the undesired site $b_i$, in contrast to the nominal cross-inhibition mechanism in
$\mathcal M_0$ given by~\eqref{eq_stop_adv}.
At the population level, persistent advocacy
for an undesired site $b\in\mathcal K^-$ can
increase $f_b(t)$ and decrease the recruitment
margin $\Delta_{gb}(t)$ in~\eqref{eq_Delta_gb}
for a desired site $g\in\mathcal K_m^*$.
Hence, the zealot attack can reduce the
reliability of the local recruitment ordering
characterized in Proposition~\ref{prop_recruit_reliability}.


\subsubsection{Starvation attack}
\label{sec_starvation_attack}
The starvation attack targets the allocation mechanism in
Section~\ref{sec_allocation}, rather than the collective decision
mechanisms in Section~\ref{sec_distributed_decision}.  
In social insect colonies, infection
can substantially change individual participation in collective
activities. Infected ants have been observed to reduce social interactions and spend more time outside the nest, while moribund
workers may leave the nest entirely
\cite{bos2012sick,heinze2010moribund}.
A similar loss of effective task resources
can occur in multi-robot systems when failures, environmental disturbances, or adversarial attacks reduce the
capabilities of robots assigned to tasks, motivating resilient task
reallocation~\cite{mayya2021resilient}.

Motivated by these observations, we model the starvation attack as an infected agent abandoning its commitment to a desired site and
temporarily becoming unavailable for a new commitment. If an infected agent~$i\in\mathcal{V}$ is committed to one of the desired sites, i.e., \textcolor{black}{if}
$z_i(t)=I$, $y_i(t)=1$, and $k_i(t)\in\mathcal K_m^*$,
\textcolor{black}{then}
the agent abandons its current commitment. Its state is updated as
\begin{align}
 y_i(t+1) &= 0,  \quad k_i(t+1) = \perp,  \quad s_i(t+1) = 0, \nonumber \\ 
\tau_i(t+1) &= 0, \quad r_i(t+1) = \max\{r_i(t),R_{\mathrm{rel}}\}, \label{eq_starvation_update}
\end{align}
where $R_{\mathrm{rel}}\in\mathbb{N}$ is the refractory duration
introduced in Section~\ref{sec_allocation}. 
Thus, an infected agent committed to a desired site abandons its commitment \textcolor{black}{at time~$t+1$} and remains temporarily unavailable for a new commitment.

This behavior \textcolor{black}{reduce}
the global occupancy of a
desired site $j\in\mathcal{K}_m^*$ following the release from~\eqref{eq_global_commit}. It can also decrease the local committed
counts $c_{\ell j}(t)$ observed by neighboring agents
$\ell\in\mathcal V$, given in~\eqref{eq_local_commit_count}.
Since committed agents also contribute to the local support
$\sigma_{\ell j}(t)$ in~\eqref{eq_local_support}, the starvation
attack may additionally reduce the locally observed support used by
the quorum mechanism in~\eqref{eq_open_state}.

Unlike the release rule in~\eqref{eq_release_prob}, which is inactive when $c_{ij}(t)\leq H_j$, the starvation attack forces an infected agent to abandon its commitment to a desired site regardless of its locally observed occupancy. The subsequent refractory period further delays recommitment. Thus, the starvation attack opposes the local allocation
feedback given in Lemma~\ref{lem:allocation_feedback} by reducing
the occupancy of desired sites and the number
of agents available to restore that occupancy.
Together, the zealot and starvation attacks
disrupt collective decision-making and allocation
through persistent advocacy of undesired sites
and forced release from desired sites, respectively.

\textcolor{black}{We summarize the contagious malicious behavior model $\mathcal M_1$ in Algorithm~\ref{alg:M1}. At each time step, the infection states are first updated according to the transmission and recovery mechanisms in Section~\ref{sec_trans_dynamics}. The updated infection states then determine which agents exhibit the zealot and starvation behaviors during the decision-making and task allocation procedure of Algorithm~\ref{alg:M0}. These malicious behaviors modify the corresponding nominal transition rules, while the remaining mechanisms of $\mathcal M_0$ are retained.}

\begin{algorithm}[t]
\caption{Contagious malicious behavior ($\mathcal M_1$)}
\label{alg:M1}
\begin{algorithmic}[1]
\REQUIRE Agent states $\{\chi_i(t),z_i(t)\}_{i\in\mathcal V}$,
positions $\{\mathbf x_i(t)\}_{i\in\mathcal V}$,
and attack parameters
\ENSURE Updated agent and infection states at $t+1$

\STATE \textbf{Infection-state update}
\FOR{each agent $i\in\mathcal V$}
    \IF{$z_i(t)=S$}
        \STATE Become infected with probability
        $p_i^{\mathrm{inf}}(t)$ in \eqref{eq_sir_beta}.
    \ELSIF{$z_i(t)=I$}
        \STATE Recover with probability
        $\gamma_I$ in \eqref{eq_sir_gamma}.
    \ENDIF
\ENDFOR

\STATE \textbf{Decision-making and allocation under attacks}
\STATE Execute one step of Algorithm~\ref{alg:M0}
using the updated infection states, with:
\STATE \quad \textbf{Zealot attack:}
\STATE \quad For infected, uncommitted, nonadvocating
agents, replace recruitment by \eqref{eq_zealot}.
\STATE \quad Set $p_{ib_i}^{\mathrm{stop}}(t)=0$
for infected agents advocating $b_i$.
\STATE \quad \textbf{Starvation attack:}
\STATE \quad For infected agents committed to
$j\in\mathcal K_m^*$, apply
\eqref{eq_starvation_update} during release.
\STATE Retain all other nominal update rules.
\end{algorithmic}
\end{algorithm}

\section{Bio-inspired defense: model $\mathcal{M}_2$}
\label{sec_M2}
We next extend $\mathcal M_1$ by introducing distributed defense
mechanisms inspired by collective disease defenses observed in social insects. Social insect colonies can modify their interaction networks after pathogen exposure to reduce disease transmission~\cite{stroeymeyt2018social}, adjust local behavior according to the perceived infection of nearby individuals~\cite{casillas2023dynamic}, reduce risky interactions when infection risk increases~\cite{konrad2018ants}, and exhibit social or spatial distancing in response to infection~\cite{bos2012sick}. Motivated by these observations, agents in $\mathcal M_2$ use locally observed infection information to reduce both the influence of infected agents on the decision-making and task allocation process and the propagation of the malicious state through the swarm.

We consider three complementary defense mechanisms that act on different channels of $\mathcal{M}_1$. Information discounting reduces the contribution of infected agents to the local advocacy information used for recruitment. Transmission mitigation reduces the probability of new infections. Repulsive motion moves susceptible agents away from nearby infected agents. These mechanisms
do not correspond one-to-one with the malicious behaviors in~$\mathcal{M}_1$. Instead, they act through different channels to reduce the influence and propagation of the malicious state.
Further,
we assume that the infection state of a neighboring agent can be locally detected during local interactions. Thus, each agent uses only the infection states of agents in its current neighbor set $\mathcal N_i(t)$, without requiring
global information.

\subsection{Information discounting}
\label{sec_information_discouting}
The zealot attack in Section~\ref{sec_zealot_attack} increases the locally observed advocacy associated with undesired sites by persistently advocating them. 
To reduce this influence,
agents assign a smaller weight to advocacy information received from infected neighbors.
This mechanism is inspired by observations that social insects adjust their local behavioral responses according to 
their infected neighbors~\cite{casillas2023dynamic}.

Let $w_I\in[0,1]$ denote the weight assigned to information from an infected neighbor, with $w_I=1$ corresponding to no information discounting. 
For each neighbor $\ell\in\mathcal{N}_i(t)$ of agent~$i$, we define
\begin{align}
\label{eq_defense_nei_weight}
   w_{\ell}(t)=\begin{cases}
       w_I &z_{\ell}(t)=I \\
       1 & z_{\ell}(t)\neq I.
   \end{cases} 
\end{align}
Based on~\eqref{eq_defense_nei_weight}, we define the effective neighborhood size of agent~$i$ as $d_i^w(t)=
\sum_{\ell\in\mathcal N_i(t)}w_\ell(t)=
d_i(t)-(1-w_I)k_i^I(t)$,
where $k_i^I(t)$ is the number of infected neighbors of agent~$i$ defined in~\eqref{eq_infected_neighbors}.

In contrast to the local advocacy fraction given in~\eqref{eq_local_ad_frac}, for site $j\in\mathcal{K}$, the weighted local advocacy fraction for site~$j$ observed by agent $i$ is
\begin{align}
\label{eq_defense_advocacy_fraction}
\widehat f_{ij}^w(t)=
\frac{\sum_{\ell\in\mathcal N_i(t)}
w_\ell(t)\boldsymbol{1}\{s_\ell(t)=j\}
}{d_i^w(t)},
\end{align}
Equation~\eqref{eq_defense_advocacy_fraction} applies when $d_i^w(t)>0$. When $d_i^w(t)=0$, we set $\widehat f_{ij}^{,w}(t)=0$ for all $j\in\mathcal K$.
Further, the recruitment probability in~\eqref{eq_recuitment_agent_site} is modified as 
\begin{align}
\label{eq_defense_recruitment}
b_{ij}^D(t)=(1-\lambda)\pi_j+\lambda\widehat f_{ij}^w(t).
\end{align}
Thus, the corresponding adoption probability in~\eqref{eq_adopt_pro} becomes
$p_{ij}^{\mathrm{adopt},D}(t)=
\frac{b_{ij}^D(t)}
{\sum_{\ell\in\mathcal K}b_{i\ell}^D(t)}$.
Thus, choosing $w_I<1$ reduces the contribution of the infected agents, i.e., the zealots,
to the locally observed advocacy information used during recruitment,
while the site quality preference $\pi_j$ remains unchanged.


\subsection{Transmission mitigation}
\label{sec_transmission_mitigation}
The second defense mechanism reduces the transmission of the malicious state. This mechanism is motivated by changes in sanitary behavior that reduce the probability of transmission during local interactions~\cite{konrad2018ants,stroeymeyt2018social}. 
We introduce a transmission mitigation factor
$\mu\in[0,1]$, where $\mu=1$ corresponds to no mitigation and smaller
values represent stronger mitigation.
We define the reduced
transmission probability per contact as
$\beta_I^{\mathrm{eff}}=\mu\beta_I$,
where $\beta_I$ is the transmission probability in Section~\ref{sec_trans_dynamics}.  
Based on the transmission probability defined in~\eqref{eq_sir_beta}, the reduced transmission probability of a susceptible agent~$i$ in $\mathcal{M}_2$ is 
\begin{align}
\label{eq_defense_infection}
p_i^{\mathrm{inf},D}(t) = 1-
(1-\mu\beta_I)^{k_i^I(t)}.
\end{align}
Equation~\eqref{eq_defense_infection}
becomes~\eqref{eq_sir_beta} when $\mu=1$.
For $\mu<1$, transmission mitigation reduces
the probability of infection and, consequently,
the propagation of malicious behavior.


\subsection{Repulsive motion}
\label{sec_repulsive_motion}
The third defense mechanism uses spatial motion to reduce local exposure to infected agents.  This mechanism is inspired by social and spatial distancing observed in
infected social insects, which can reduce contact between infectious and
susceptible individuals~\cite{bos2012sick}.
For a susceptible 
agent~$i$, 
we define the local repulsive direction from its infected neighbors as
\begin{align}
\label{eq_infected_rep}
\mathbf r_i^I(t)=\sum_{\substack{
\ell\in\mathcal{N}_i(t)\\
z_\ell(t)=I}}
\frac{\mathbf x_i(t)-\mathbf x_\ell(t)
}{\|\mathbf x_i(t)-\mathbf x_\ell(t)\|}.
\end{align}
We assume that distinct interacting agents do not occupy the same position so \textcolor{black}{that} the repulsive direction
in~\eqref{eq_infected_rep} is well defined.
If agent $i$ has no infected neighbors, we set $\mathbf r_i^I(t)=\mathbf 0$.  
Further,
let $\mathbf x_i^{\mathrm{base}}(t+1)$ denote the position that would be generated \textcolor{black}{at time $t+1$} in the absence of the repulsive defense mechanism. For a susceptible agent~$i$, the defended motion is
\begin{align}
\label{eq_defense_motion}
\mathbf x_i(t+1)
=\Pi_{\mathcal A}\left(
\mathbf x_i^{\mathrm{base}}(t+1)+
\eta_{\mathrm{rep}}\mathbf r_i^I(t)
\right),
\end{align}
where $\eta_{\mathrm{rep}}\geq 0$ determines the strength of repulsive motion and $\Pi_{\mathcal A}$ denotes the Euclidean projection onto the workspace $\mathcal A$. In addition, recovered agents are immune to the malicious state and therefore follow the baseline motion without the repulsive component.
Thus, susceptible agents move away from their  infected neighbors. Since the
proximity graph $\mathcal G(t)$ depends on agent positions, this mechanism can change subsequent neighborhoods and reduce future interactions with infected agents. Different from transmission
mitigation in Section~\ref{sec_transmission_mitigation}, which reduces the probability of transmission during an existing local interaction,
repulsive motion modifies the spatial interaction pattern itself. 

\textcolor{black}{The proposed defense model $\mathcal M_2$ is summarized in Algorithm~\ref{alg:M2}. The model retains the nominal decision-making and allocation mechanisms of $\mathcal M_0$ and the contagious malicious behaviors of $\mathcal M_1$, while introducing three defense mechanisms. Transmission mitigation modifies the infection probability, information discounting reduces the contribution of infected neighbors to recruitment, and repulsive motion modifies the movement of susceptible agents. These defenses are incorporated into the corresponding update stages without changing the remaining nominal rules. In Algorithms~\ref{alg:M1} and~\ref{alg:M2}, the references to Algorithm~\ref{alg:M0} denote its decision-making and allocation update for a single time step, with the specified attack and defense modifications applied during the corresponding transition stages.}

\begin{algorithm}[t]
\caption{Distributed bio-inspired defense ($\mathcal M_2$)}
\label{alg:M2}
\begin{algorithmic}[1]
\REQUIRE Agent states $\{\chi_i(t),z_i(t)\}_{i\in\mathcal V}$,
positions $\{\mathbf x_i(t)\}_{i\in\mathcal V}$,
and defense parameters $w_I,\mu,\eta_{\mathrm{rep}}$
\ENSURE Updated agent and infection states at $t+1$

\STATE \textbf{Transmission mitigation}
\FOR{each agent $i\in\mathcal V$}
    \IF{$z_i(t)=S$}
        \STATE Become infected with probability
        $p_i^{\mathrm{inf},D}(t)$ in
        \eqref{eq_defense_infection}.
    \ELSIF{$z_i(t)=I$}
        \STATE Recover with probability
        $\gamma_I$ in \eqref{eq_sir_gamma}.
    \ENDIF
\ENDFOR

\STATE \textbf{Decision-making and allocation under defense}
\STATE Execute the decision-making and allocation
stage of Algorithm~\ref{alg:M1}, with:
\STATE \quad \textbf{Information discounting:}
\STATE \quad Compute weighted advocacy using
\eqref{eq_defense_nei_weight}--%
\eqref{eq_defense_advocacy_fraction}.
\STATE \quad Replace nominal recruitment using
\eqref{eq_defense_recruitment}
and the defended adoption probability.
\STATE \quad \textbf{Repulsive motion:}
\STATE \quad For susceptible agents, apply
\eqref{eq_defense_motion} during the motion update.
\STATE Retain the zealot and starvation attacks
and all other nominal update rules.
\end{algorithmic}
\end{algorithm}

\subsection{Analytical effects of the defense mechanisms}
We next characterize how the three defense mechanisms  affect the malicious processes in $\mathcal{M}_1$.
For information discounting in Section~\ref{sec_information_discouting}, consider a desired site $g\in\mathcal K_m^*$ and an undesired site $b\in\mathcal K^-$. 
Let $d_i^{\mathrm{SR}}(t)=d_i(t)-k_i^I(t)$ denote the number of
noninfected neighbors, i.e., susceptible or recovered agents, of
agent~$i$ \textcolor{black}{at time~$t$}.
We further define the number of noninfected neighbors advocating site
$j\in\mathcal K$ as
$a_{ij}^{\mathrm{SR}}(t)=
\sum_{\substack{\ell\in\mathcal N_i(t),
z_\ell(t)\neq I
}}\boldsymbol{1}\{s_\ell(t)=j\}$.
For a desired site~$g\in\mathcal{K}^*_m$ and an undesired site~$b\in\mathcal{K}^-$, we define the advocacy difference of noninfected neighbors of agent~$i$ advertising sites~$g$ and~$b$ as 
$A_{i,gb}(t)=
a_{ig}^{\mathrm{SR}}(t)-
a_{ib}^{\mathrm{SR}}(t)$.

Consider the worst-case local zealot behavior where all~$k_i^I(t)$ infected neighbors of agent $i$ advocate the undesired site
$b$.
When the number of noninfected
neighbors $d_i^{\mathrm{SR}}(t)+w_Ik_i^I(t)>0$, the difference between the
weighted local advocacy fractions of sites $g$ and $b$ is
\begin{align}
\label{eq_weighted_margin}
F_{i,gb}(w_I)=\widehat f_{ig}^w(t)-\widehat f_{ib}^w(t)=
\frac{A_{i,gb}(t)-w_Ik_i^I(t)
}{d_i^{\mathrm{SR}}(t)+w_Ik_i^I(t)}.
\end{align}
Thus, $F_{i,gb}(w_I)$ measures the relative local advocacy information for the desired site~$g$ over the undesired site~$b$ after information from infected neighbors is discounted. 
From~\eqref{eq_defense_recruitment}, the difference in recruitment evidence is
\begin{align}
\label{eq_defense_margin}
b_{ig}^D(t)-b_{ib}^D(t)
=(1-\lambda)(\pi_g-\pi_b)+\lambda F_{i,gb}(w_I).
\end{align}




\textcolor{black}{We next characterize the effects of the three defense mechanisms on the local dynamics of $\mathcal{M}_2$. The following proposition establishes how the corresponding defense parameters affect these mechanisms for a fixed local state. The result describe the mechanisms through local interactions rather than establishing global resilience guarantees for the complete
swarm dynamics.}
\begin{proposition}
\label{prop_defense}
For a fixed local state, the defense mechanisms in $\mathcal{M}_2$ satisfy the following properties:
\begin{itemize}
    \item 
Under the worst-case local zealot behavior where all~$k_i^I(t)$ infected neighbors of agent $i$ advocate the undesired site~$b$,
decreasing $w_I$ does not decrease
    $F_{i,gb}(w_I)$ from~\eqref{eq_weighted_margin} and  does not decrease the relative recruitment
    evidence for the desired site~$g$ relative to the undesired site~$b$;
    \item Decreasing the transmission mitigation factor 
    $\mu$ does not increase the transmission probability
    $p_i^{\mathrm{inf},D}(t)$.
    \item For a susceptible agent~$i$ and a fixed local configuration with
$\mathbf r_i^I(t)\neq\mathbf 0$, increasing
$\eta_{\mathrm{rep}}$ increases the magnitude of the repulsive component in~\eqref{eq_defense_motion}.
\end{itemize}
\end{proposition}


\begin{proof}
See~\ref{Appen_proof_prop_defense}  in the Supporting Information.
\end{proof}


The defense mechanisms in $\mathcal M_2$ modify specific channels of $\mathcal M_1$ while the  mechanisms of $\mathcal M_0$ remain active. Recruitment, cross-inhibition, local quorum sensing,
and soft-band allocation continue to regulate collective behavior. In particular, when the starvation attack decreases the
locally observed occupancy of a desired site, the soft-band allocation mechanism can still increase the local commitment pressure toward that
site. Thus, $\mathcal M_2$ can reduce both the influence and propagation of contagious malicious behavior.

\section{Simulation and Experiment}
\label{sec_Sim_Exp}
In this section, we evaluate the proposed framework through simulations and experiments on the Robotarium platform~\cite{wilson2020robotarium}.
We first illustrate $\mathcal{M}_0$, $\mathcal{M}_1$, and $\mathcal{M}_2$ and introduce performance metrics in Section~\ref{Sec_Simulation}, followed by implementations on simulated and physical robots in Sections~\ref{sec_simulation_simulator} and~\ref{sec_robotarium}, respectively.
The implementation details and results are available online\footnote{https://github.com/baikeshe/BioInspired-Swarms}.
\subsection{Simulation}
\label{Sec_Simulation}
We first use agent-based simulations to illustrate the collective decision-making and task allocation framework $\mathcal{M}_0$, the contagious malicious behavior in
 $\mathcal{M}_1$, and the defense mechanisms in $\mathcal{M}_2$. Unless otherwise stated, the simulations use the same 
swarm, site, motion, communications, and decision parameters, while the enabled attack and defense mechanisms and their associated parameters are varied across the configurations.

We consider $N=800$ agents and $n=30$ candidate sites \textcolor{black}{indexed over} $\mathcal{K}=\{1,2,\dots,30\}$, where the swarm seeks to identify and allocate agents among $m=10$ desired sites, given by \textcolor{black}{indices}~$\mathcal{K}_m^*=\{1,\dots,10\}$. The agents move in a $10\times 10~\mathrm{m}$ workspace and interact with agents within \textcolor{black}{a} communication radius \textcolor{black}{of} ${R=0.8~\mathrm{m}}$. 
We model agents as points and
collision avoidance is not considered.
Agents evolve according to simple
discrete-time kinematic motion, where advocating and committed agents
move toward their associated sites and uncommitted agents perform a
random walk. Under the repulsive motion defense mechanism, susceptible agents
additionally move away from locally observed infected neighbors.
Each site~$j\in\mathcal{K}$ has desired capacity $C_j=50$, and we use $\delta_C=0.5$ \textcolor{black}{so} that the allocation band is $[C_j^\mathrm{low}, C_j^\mathrm{high}]=[25, 75]$.
The recruitment and cross-inhibition parameters are $\lambda=0.6$ and $\beta=0.08$, respectively. The local quorum opening and closing thresholds are set to $Q_j^{\mathrm{start}}=0.4C_j=20$ and 
$Q_j^{\mathrm{stop}}=0.2C_j=10$ for all sites, respectively. 
Each run lasts $T=2000$ time steps, and each reported configuration is evaluated over $N_{\mathrm{run}}=20$ independent Monte Carlo runs. 
For the malicious behaviors in~$\mathcal{M}_1$, we consider a set of five undesired sites $\mathcal{K}^-=\{14,17,19,22,27\}$ that are targeted by infected agents. Under the zealot attack, an infected agent persistently advocates its assigned undesired site according to~\eqref{eq_zealot}.
Thus, an infected agent
committed to a desired site abandons its
commitment according to~\eqref{eq_starvation_update}.
The transmission probability $\beta_I$, recovery probability
$\gamma_I$, number of initially infected agents, and enabled defense
parameters are specified separately for each implementation.


\begin{figure}
    \centering
    \includegraphics[width=1\linewidth]{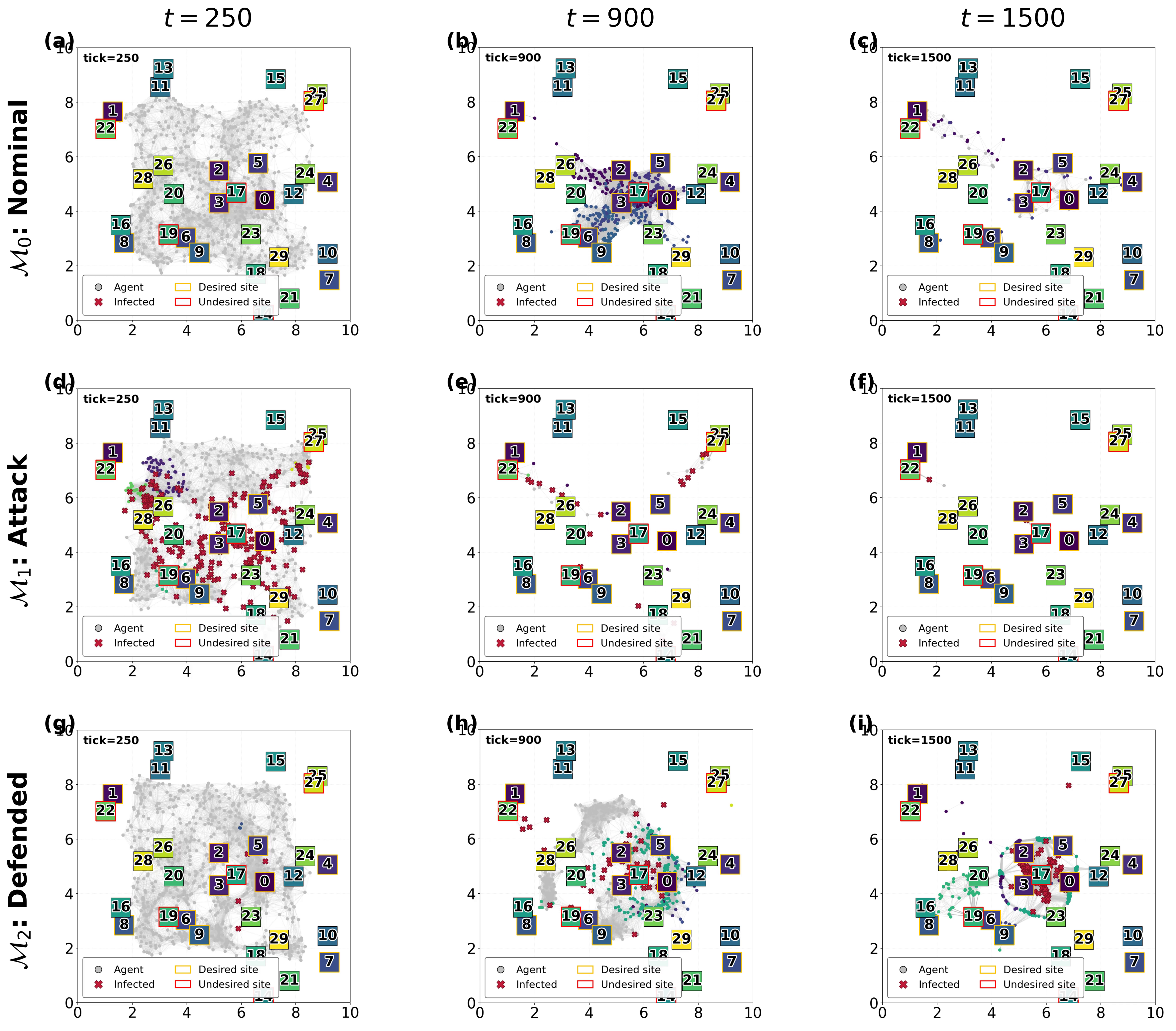}
    \caption{Swarm snapshots under $\mathcal{M}_0$, $\mathcal{M}_1$, and $\mathcal{M}_2$. The columns show the swarm at $t=250$, $900$, and $1500$. The first row corresponds to the  model $\mathcal{M}_0$, the second row to the model with contagious malicious behavior $\mathcal{M}_1$, and the third row to the model with defense mechanisms $\mathcal{M}_2$.}
    \label{fig_simulation_three_by_three}
\end{figure}

Figure~\ref{fig_simulation_three_by_three} illustrates representative
swarm configurations under $\mathcal M_0$, $\mathcal M_1$, and
$\mathcal M_2$ at $t=250$, $900$, and $1500$. In the snapshots, the interaction edges represent the time-varying proximity network, while committed agents are colored according to their selected sites and infected agents are highlighted in red. Figures~\ref{fig_simulation_three_by_three}(a)--(c) show that, under $\mathcal{M}_0$, the agents identify the desired sites and allocate themselves accordingly. Then,
Figures~\ref{fig_simulation_three_by_three}(d)--(f) illustrate how malicious behavior spreads through local interactions and  disrupts both collective decision-making and task allocation under $\mathcal{M}_1$. Figures~\ref{fig_simulation_three_by_three}(g)--(i) show that the proposed defense mechanisms under $\mathcal{M}_2$ reduce the influence and spread of malicious behavior, allowing the swarm to maintain its allocation toward the desired sites.



We quantify collective allocation performance and malicious state
propagation using three metrics.
Let $N_{\mathrm{run}}$ denote the total number of simulation runs, and let $n_j^{(r)}(t)$ denote the number of agents committed to site $j$ at time $t$ in run $r$.
First, we define the fill probability as the fraction of runs in which all desired sites reach their lower allocation bounds at least
once, given by
$P_{\mathrm{fill}}
=
\frac{1}{N_{\mathrm{run}}}
\sum_{r=1}^{N_{\mathrm{run}}}
\boldsymbol{1}
\Big\{
\exists t\in\{1,\ldots,T\}:
n_j^{(r)}(t)\geq L_j,
\textnormal{ for all } j\in\mathcal{K}^{*}_{m}
\Big\}.$

Then, we define the sustained lower-band coverage as
\begin{align*}
C_{\mathrm{low}}=\frac{1}{N_{\mathrm{run}}}
\sum_{r=1}^{N_{\mathrm{run}}}
\frac{1}{T}
\sum_{t=1}^{T}
\boldsymbol{1}
\Big\{
n_j^{(r)}(t)\geq L_j,
\textnormal{ for all } j\in\mathcal K_m^*
\Big\}.
\end{align*}
While $P_{\mathrm{fill}}$ measures whether the swarm satisfies the lower allocation bounds of all desired sites during a simulation run, $C_{\mathrm{low}}$
measures the fraction of time during which all desired sites
simultaneously satisfy their lower allocation bounds.
Both metrics evaluate whether the desired sites receive sufficient agents based on their lower allocation bounds, rather than requiring the global allocation vector to remain in the complete desired allocation set $\mathcal B^*$.

Finally, because recovered agents remain immune and do not return to the susceptible state, we measure the fraction of agents that have been infected at least once by the end of the run as
$F_{\mathrm{inf}}
=
\frac{1}{N_{\mathrm{run}}}\sum_{r=1}^{N_{\mathrm{run}}}
\frac{N-S^{(r)}(T)}{N}$,
where $S^{(r)}(T)$ is the number of susceptible agents remaining at the end of run~$r$. Hence, larger $P_{\mathrm{fill}}$ and $C_{\mathrm{low}}$ indicate better collective allocation performance, whereas
smaller $F_{\mathrm{inf}}$ indicates less propagation of the malicious state.

\subsubsection{Zealot attack with information discounting only} 
We first evaluate the effect of information discounting under the zealot attack, with the other defense mechanisms disabled. We consider
$w_I\in\{1,0.5,0.3,0.2,0.1,0.01\}$
as the weight assigned to advocacy received from infected neighbors in~\eqref{eq_defense_nei_weight}, where $w_I=1$ corresponds to no
information discounting.
In this simulation, we set
$\beta_I=2.8\times10^{-4}$ and $\gamma_I=2\times10^{-3}$ with three initially infected agents.
As shown in Figure~\ref{fig_individual_defense}(a),
$P_{\mathrm{fill}}=45\%$ at $w_I=1$ and reaches its largest value of $75\%$ at $w_I=0.01$.
Although the improvement in $P_{\mathrm{fill}}$
is not monotonic over the tested values, information discounting can improve allocation performance by reducing the influence of infected zealots.
However, $F_{\mathrm{inf}}$ remains between approximately $70\%$ and $92\%$, without a systematic monotonic trend, since information discounting does not directly modify the transmission process.

\subsubsection{Starvation attack with transmission mitigation only} 
We  evaluate the effect of transmission mitigation under the starvation attack, without other defense mechanisms.
We consider $\mu\in\{1,0.7,0.5,0.3,0.2,0.1\}$, where $\mu=1$ corresponds to no transmission mitigation. 
We set $\beta_I=2\times10^{-4}$, $\gamma_I=2\times10^{-4}$, and three initially infected agents. 
As shown in Figure~\ref{fig_individual_defense}(b), 
$P_{\mathrm{fill}}$ increases from $10\%$ at $\mu=1$ to $100\%$ at $\mu=0.1$. Meanwhile, $F_{\mathrm{inf}}$ decreases from~$88\%$ to~$9\%$.
These results indicate that transmission mitigation limits the spread of malicious behavior. Thus, the number of agents affected by the starvation attack are reduced. 


\subsubsection{Starvation attack with repulsive motion only} 

\begin{figure}
\centering\includegraphics[width=1\linewidth]{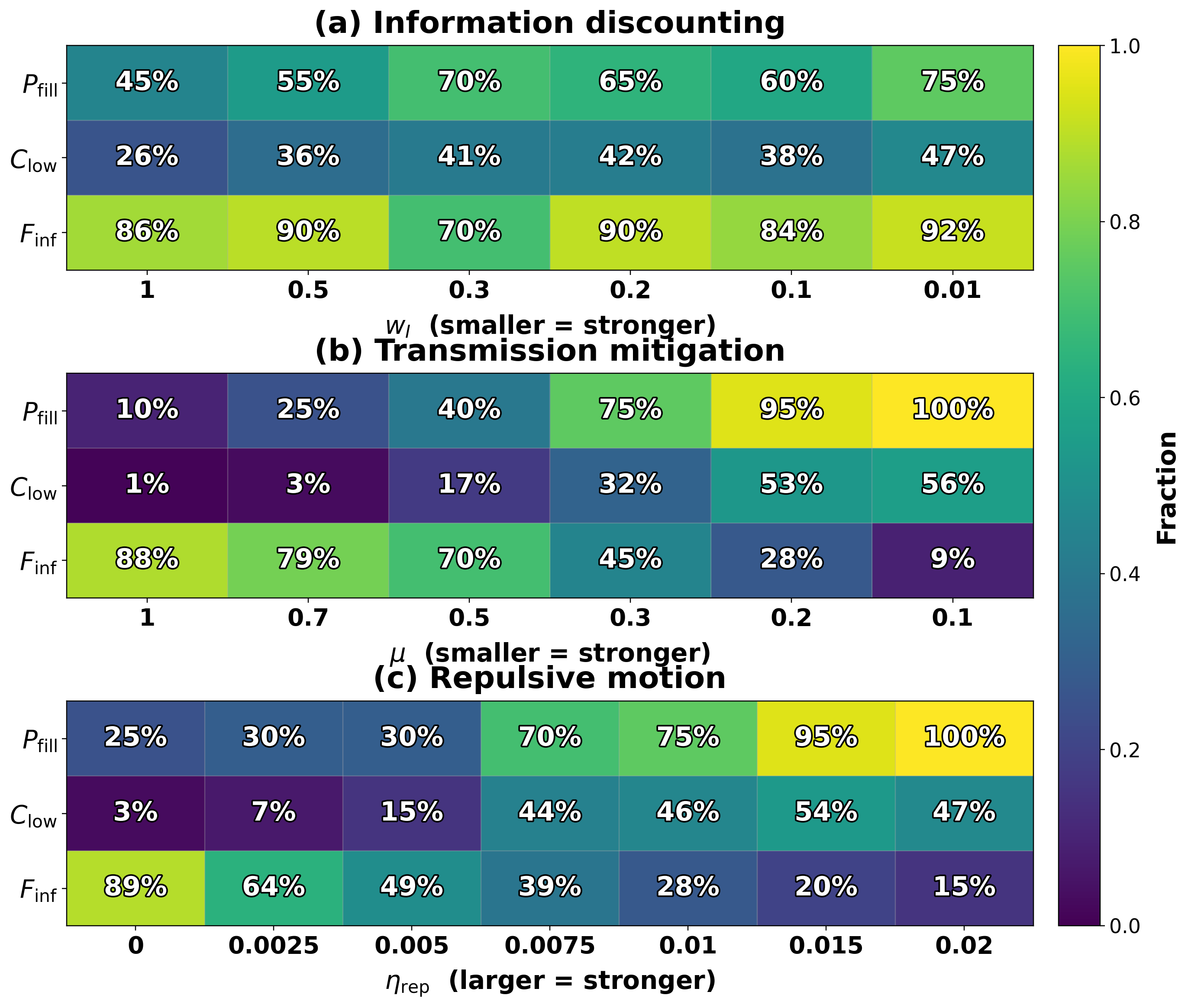}
\caption{Heatmap summary of the three individual defense mechanisms. Each row reports $P_{\mathrm{fill}}$, $C_{\mathrm{low}}$, and $F_{\mathrm{inf}}$ for the corresponding defense mechanism. The first two metrics evaluate collective allocation performance, while $F_{\mathrm{inf}}$ measures the propagation of the contagious malicious state.}
    \label{fig_individual_defense}
\end{figure}

We evaluate the effect of repulsive
motion under the starvation attack, without other defense mechanisms.
We consider $\eta_{\mathrm{rep}}\in\{0,0.0025,0.005,0.0075,0.01,0.015,0.02\}$, with $\beta_I=2.5\times10^{-4}$, $\gamma_I=9\times10^{-4}$, and three initially infected agents. As shown in Figure~\ref{fig_individual_defense}(c), when $\eta_{\mathrm{rep}}=0$, we obtain $P_{\mathrm{fill}}=25\%$, $C_{\mathrm{low}}=3\%$, and $F_{\mathrm{inf}}=89\%$. As $\eta_{\mathrm{rep}}$ increases, susceptible agents move more strongly away from infected neighbors, reducing their exposure. Consequently, $F_{\mathrm{inf}}$ decreases from $89\%$ to $15\%$, while $P_{\mathrm{fill}}$ increases from $25\%$ to $100\%$. Meanwhile, $C_{\mathrm{low}}$ generally increases, reaching approximately $54\%$ at $\eta_{\mathrm{rep}}=0.015$, before decreasing to $47\%$ at $\eta_{\mathrm{rep}}=0.02$. These results show that repulsive motion can limit malicious state propagation and improve collective allocation performance. However, the decrease in sustained lower-band coverage at larger repulsion strengths suggests that stronger repulsive motion can also interfere with collective allocation, possibly by altering the local interaction network needed for recruitment and commitment.

\subsubsection{Combined attacks and defense mechanisms}
\begin{figure}
\centering\includegraphics[width=1\linewidth]{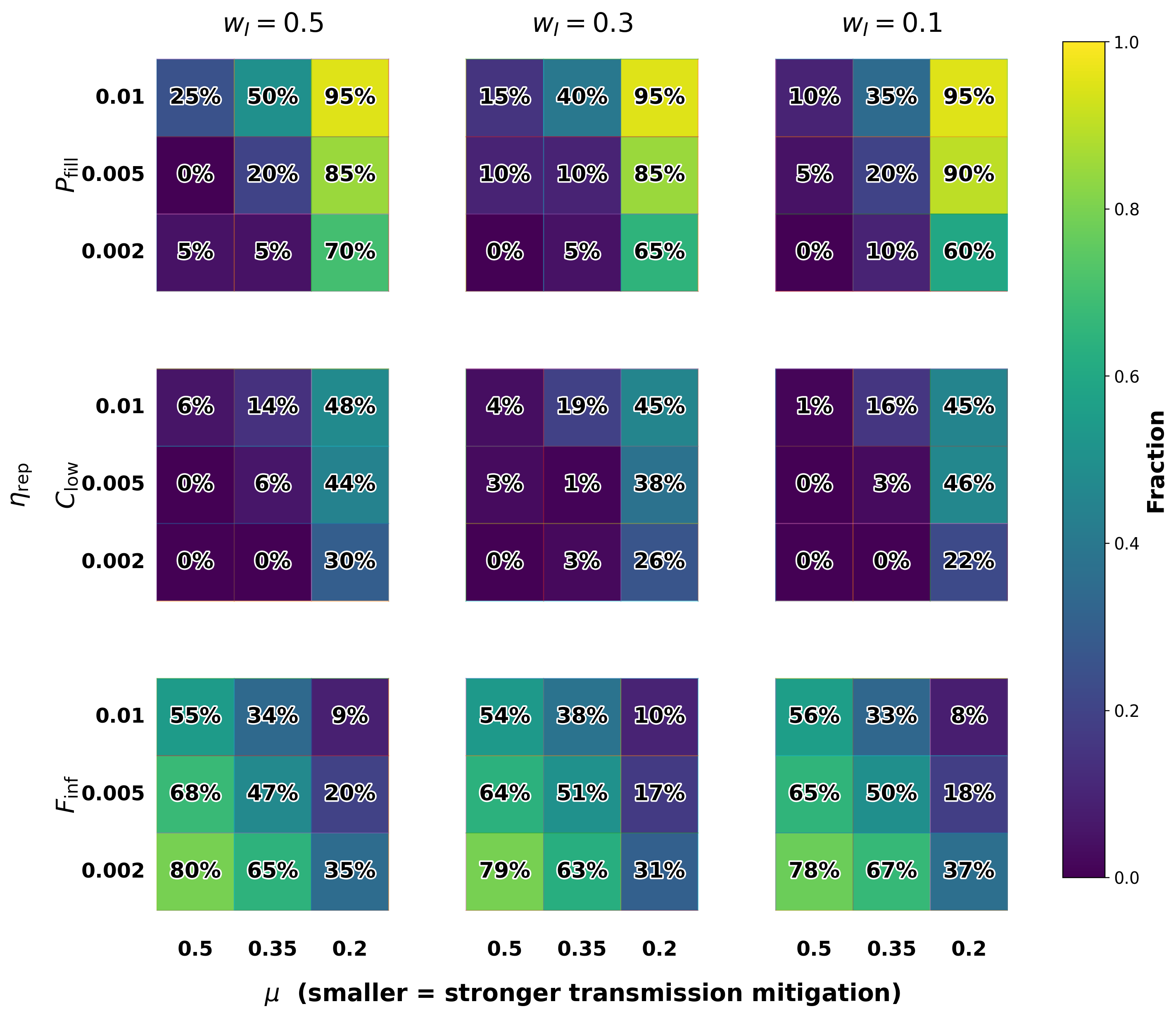}
    \caption{Combined effects of information discounting, transmission mitigation,
    and repulsive motion under zealot and starvation attacks.
    The three column groups correspond to
    $w_I\in\{0.5,0.3,0.1\}$.
    Within each group, the columns correspond to
    $\mu\in\{0.5,0.35,0.2\}$ and the rows correspond to
    $\eta_{\mathrm{rep}}\in\{0.01,0.005,0.002\}$.
    The three heatmaps show the probability of satisfying the desired
    lower allocation bounds $P_{\mathrm{fill}}$, the sustained
    lower-bound coverage $C_{\mathrm{low}}$, and the fraction of agents
    ever infected $F_{\mathrm{inf}}$.
    Smaller $w_I$ and $\mu$ correspond to stronger information
    discounting and transmission mitigation, respectively, while larger
    $\eta_{\mathrm{rep}}$ corresponds to stronger repulsive motion.
    Each parameter combination is evaluated over $20$ Monte Carlo runs.}
    \label{fig_all_defense}
\end{figure}

Finally, we activate both the zealot and starvation attacks together with all three defense mechanisms in $\mathcal{M}_2$.
We use $\beta_I=\gamma_I=10^{-3}$ with three
initially infected agents and consider
$w_I\in\{0.5,0.3,0.1\}$, $\mu\in\{0.5,0.35,0.2\}$, and $\eta_{\mathrm{rep}}\in\{0.002,0.005,0.01\}$. Each parameter combination is evaluated over~$20$ Monte Carlo runs.
Figure~\ref{fig_all_defense} summarizes the
resulting collective allocation performance and
malicious state propagation.

Figure~\ref{fig_all_defense} shows that,
under the relatively weak defense setting $(w_I,\mu,\eta_{\mathrm{rep}})=(0.5,0.5,0.002)$,
we obtain $P_{\mathrm{fill}}=5\%$, $C_{\mathrm{low}}\approx0\%$, and
$F_{\mathrm{inf}}=80\%$. Thus, the contagious malicious state spreads through a large portion of the swarm, while the desired sites rarely receive sufficient agents.
To illustrate the effect of transmission mitigation, we fix $w_I=0.3$ and $\eta_{\mathrm{rep}}=0.01$. Decreasing $\mu$ from $0.35$ to $0.2$ increases $P_{\mathrm{fill}}$ from $40\%$ to $95\%$
and $C_{\mathrm{low}}$ from $19\%$ to $45\%$,
while reducing $F_{\mathrm{inf}}$ from $38\%$
to $10\%$. These results show that stronger transmission mitigation limits the spread of malicious behavior and improves collective allocation performance.
Repulsive motion provides an additional improvement. For fixed $w_I=0.3$ and $\mu=0.2$, increasing $\eta_{\mathrm{rep}}$ from $0.005$ to $0.01$ increases $P_{\mathrm{fill}}$ from $85\%$ to $95\%$ and $C_{\mathrm{low}}$ from $38\%$ to $45\%$, while reducing $F_{\mathrm{inf}}$ from $17\%$ to $10\%$. Thus, stronger repulsive motion can further reduce malicious state propagation and improve allocation performance when combined with transmission mitigation.

In contrast, information discounting has a less
pronounced effect under stronger transmission
mitigation and repulsive motion.
For $\mu=0.2$ and $\eta_{\mathrm{rep}}=0.01$,
all three values \textcolor{black}{of} $w_I\in\{0.5,0.3,0.1\}$
yield $P_{\mathrm{fill}}=95\%$.
The corresponding $C_{\mathrm{low}}$ values are
approximately $48\%$, $45\%$, and $45\%$,
while $F_{\mathrm{inf}}$ is approximately
$9\%$, $10\%$, and $8\%$, respectively.
These results indicate that stronger information
discounting does not necessarily improve allocation performance when the spread of malicious behavior has already been substantially reduced.
Overall, transmission mitigation has the
most pronounced effect on collective allocation
performance over the tested parameter ranges,
with repulsive motion providing complementary
benefits.

\subsection{Simulation: Robotarium Simulator}
\label{sec_simulation_simulator}
We next implement the proposed framework using simulated GTernal robots in the Robotarium simulator~\cite{kim2024gternal,wilson2020robotarium}.
In contrast to the agent-based simulations in Section~\ref{Sec_Simulation}, the robots have a diameter of approximately $0.11~\mathrm{m}$ and follow 
\textcolor{black}{non-holonomic}
unicycle dynamics~\cite{kim2024gternal,wilson2020robotarium}. They interact via a time-varying spatial neighborhood, while safety guarantees are enforced through the Robotarium's \textcolor{black}{built-in} barrier certificates~\cite{kim2024gternal,wilson2020robotarium}.


We evaluate the framework with $N=50$ robots
in a simulated arena of size $7.16\times4.47~\mathrm{m}$, enlarged from
the physical Robotarium workspace of
$3.2\times2.0~\mathrm{m}$.
The desired sites are $\mathcal{K}^*_m=\{1,2\}$, the undesired site is $\mathcal{K}^-=\{4\}$, and the common site is $\{3\}$. Each site~$j$ has desired capacity $C_j=20$. We use $\delta_C=0.1$, which gives the allocation band $[C_j^{\mathrm{low}},C_j^{\mathrm{high}}]=[18,22]$. The communication radius is $R=1.4~\mathrm{m}$. Under this configuration, each robot interacts with approximately one third of the other robots on average during the simulation.
Each run lasts $T=3000$ time steps of $0.165~\mathrm{s}$, for a total of $495~\mathrm{s}$. A run is considered successful if the average number of committed robots at each desired site over the second half of the run is at least $C_j^{\mathrm{low}}=18$. Unlike $P_{\mathrm{fill}}$ and $C_{\mathrm{low}}$ defined in Section~\ref{Sec_Simulation},
this criterion evaluates the time-averaged
occupancy of each desired site.



\begin{figure}[t]
\centering\includegraphics[width=0.95\columnwidth]{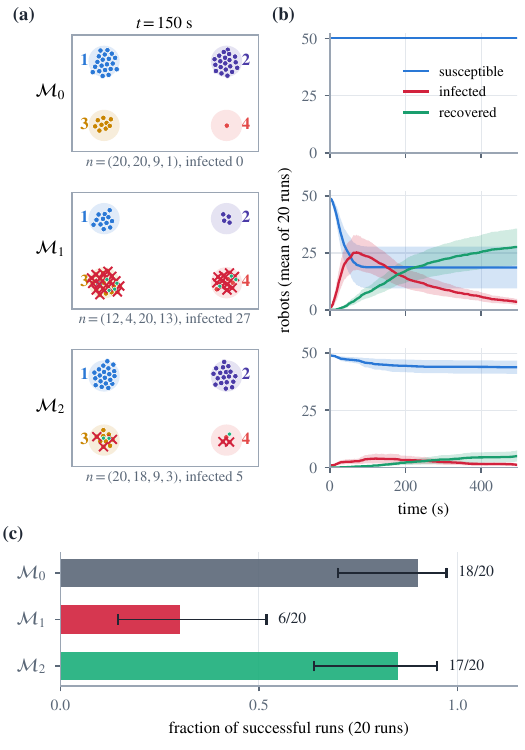}
    \caption{Robotarium simulator results with $N=50$ robots.
    (a) Representative snapshots at $t=150~\mathrm{s}$ under $\mathcal M_0$, $\mathcal M_1$, and $\mathcal M_2$, starting from the same initial configuration. Sites~$1$ and~$2$ are desired, site~$3$ is common, and site~$4$ is undesired. The shaded discs are for visualization only. Robot colors indicate their committed sites. Red crosses indicate infected robots, and green dots indicate recovered robots. (b) Mean numbers of susceptible, infected, and recovered
     robots across $20$ runs, with shaded bands indicating $95\%$ confidence intervals for the means. (c) Fraction of successful runs out of $20$, with $95\%$ Wilson confidence intervals.
    }
    \label{fig_simulator_n50_sum}
\end{figure}

In $\mathcal M_1$, one robot is initially infected. We use ${\beta_I=2\times10^{-3}}$ and ${\gamma_I=7\times10^{-4}}$ in this simulation. Both the zealot and starvation attacks introduced in Sections~\ref{sec_zealot_attack}
and~\ref{sec_starvation_attack}, \textcolor{black}{respectively}, are activated. In $\mathcal M_2$, all three defense mechanisms introduced in Section~\ref{sec_M2} are enabled, with $w_I=0.1$, $\mu=0.2$, and $\eta_{\mathrm{rep}}=6\times10^{-3}$.
The recruitment and cross-inhibition parameters are $\lambda=0.3$ and $\beta=0.04$, respectively.
The quorum opening and closing thresholds are
one and zero robots, respectively.
\textcolor{black}{The Robotarium implementation supplements the local allocation rules in Section~\ref{sec_allocation} with additional population-level adjustments. These adjustments are used to improve allocation among the desired sites but are not included in the local analytical results of Section~\ref{Sec_Analytical_M_0}.}
The commitment probability toward a locally underfilled desired site is scaled by a factor of $0.4$. Once the two sites with the largest aggregate committed populations are the desired sites, a minimum release probability of
$0.002$ per time step is applied to robots committed to a site whose aggregate committed population reaches $C_j^{\mathrm{high}}-1$.
We evaluate each configuration over $N_{\mathrm{run}}=20$
runs, using the same set of $20$ random seeds across
all configurations.


Figure~\ref{fig_simulator_n50_sum}(a) shows representative snapshots at $t=150~\mathrm{s}$. Under $\mathcal M_0$, robots are allocated to the two desired sites. Under $\mathcal M_1$, $27$ robots are infected and only $4$ robots are committed to site~$2$. In contrast, under $\mathcal M_2$, only $5$ robots are infected, while sites~$1$ and~$2$ have $20$ and $18$ committed robots, respectively.
Figure~\ref{fig_simulator_n50_sum}(b) summarizes the malicious state propagation  across all $20$ runs. In model~$\mathcal M_1$,
the mean number of infected robots peaks at~
$25$ around $t=70~\mathrm{s}$, with a median of $41$ robots infected at least once per run.
In contrast, the mean number of infected robots remains at or below~$4$ throughout the simulation under model~$\mathcal M_2$.
Further, Figure~\ref{fig_simulator_n50_sum}(c) shows that
the task completion success rate decreases from $18$ out of $20$ runs under $\mathcal M_0$ to $6$ out of $20$ runs under $\mathcal M_1$, and increases to $17$ out of $20$ runs under $\mathcal M_2$. These results illustrate the defense mechanisms can limit the effects of contagious malicious behavior and improve collective performance in mobile robot simulations with unicycle dynamics and collision avoidance.


\subsection{Hardware Experiments on the Robotarium}
\label{sec_robotarium}
We further implement the proposed framework on the physical Robotarium platform using the maximum supported number of $N=18$ robots in a $3.2\times2.0~\mathrm{m}$ arena~\cite{wilson2020robotarium}.
The experimental configuration follows Section~\ref{sec_simulation_simulator} with three changes. First, each site has a desired capacity of $C_j=6$, and we set $\delta_C=0.25$, giving an allocation band of $[L_j,H_j]=[4,8]$. 
Second, each run lasts $2500$ time steps, corresponding to $412.5~\mathrm{s}$ after the initial deployment of the robots from the charging stations. Third, we set $\mu=0.1$ in $\mathcal M_2$. To facilitate a consistent comparison across the three cases, we use the same random seed. The logged robot states are overlaid on the overhead camera images.

\begin{figure*}[t]
    \centering    \includegraphics[width=\textwidth]{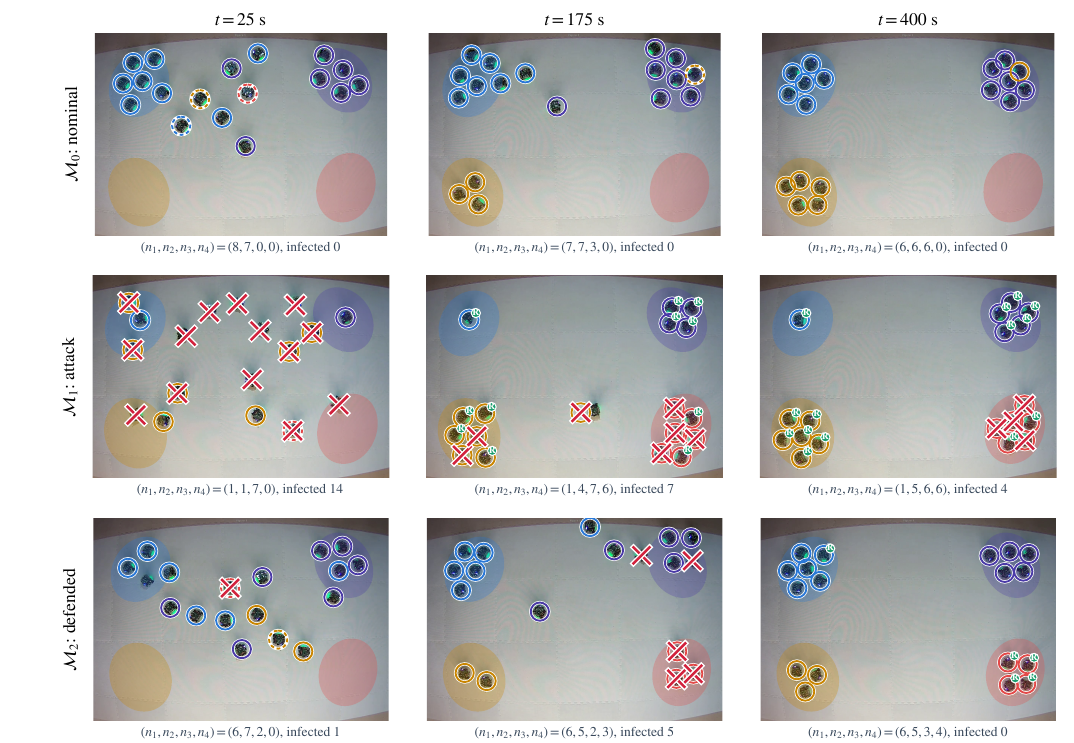}
   \caption{Hardware implementation on the physical Robotarium with $N=18$ robots under $\mathcal M_0$, $\mathcal M_1$, and $\mathcal M_2$ (rows) at $t=25$, $175$, and $400~\mathrm{s}$ (columns). The logged robot states are overlaid on the overhead camera images. Colored rings indicate the sites to which robots are committed, even if the robots have yet to arrive, while dashed rings indicate advocacy. Red crosses mark infected robots, and green markers mark recovered robots. Shaded discs show site locations for visualization only. The commitment counts $(n_1,n_2,n_3,n_4)$ and the number of infected robots are reported below each snapshot.}
\label{fig_hardware}
\end{figure*}

Figure~\ref{fig_hardware} shows the hardware implementation at $t=25$, $175$, and $400~\mathrm{s}$ under the three proposed models. The colored rings indicate the sites to which robots are committed, although the robots may still be moving toward their corresponding sites. The first row of Figure~\ref{fig_hardware} shows that, under~$\mathcal M_0$, the robots are primarily committed to the desired sites $\mathcal K_m^*=\{1,2\}$, marked in blue and purple. At $t=400~\mathrm{s}$, the two desired sites have~$6$ committed robots each, both within the desired allocation band $[4,8]$.
The second row of Figure~\ref{fig_hardware} illustrates the effects of contagious malicious behavior under $\mathcal M_1$. The contagious malicious state propagates through local interactions among robots, while infected robots, marked by red crosses, disrupt collective allocation. At $t=400~\mathrm{s}$, only $1$ robot remains committed to site~$1$, while~$6$ robots are committed to each of the common site~$3$ and the undesired site~$4$. Thus, the hardware experiment illustrates how contagious malicious behavior can disrupt collective allocation by redirecting robots toward non-desired sites.
In contrast, the third row of Figure~\ref{fig_hardware} shows that the proposed defense mechanisms in $\mathcal M_2$ mitigate the spread and effects of contagious malicious behavior while maintaining allocation to the desired sites. At $t=25$, $175$, and $400~\mathrm{s}$, both sites~$1$ and~$2$ have sufficient committed robots to satisfy their respective lower allocation bounds, despite the presence of infected robots at some time steps. The observations  demonstrate the implementation of the proposed framework on physical mobile robots under spatial interactions and robot motion constraints.



\section{Conclusion}
\label{sec_conclusion}
In this work, we developed a bio-inspired framework for resilient collective decision-making
and task allocation in robot swarms under contagious malicious behavior.
The framework combines local collective decision and allocation mechanisms with contagious attack dynamics and distributed defense mechanisms. Our analytical results characterize properties of the local mechanisms, while the simulations
demonstrate that contagious malicious behavior can substantially disrupt collective allocation
and that the proposed defenses can reduce its impact.
The Robotarium simulator illustrates the framework with mobile robot dynamics and collision avoidance. We further demonstrate the proposed framework 
with mobile robots under contagious malicious behavior
on the physical Robotarium.  

Future work will focus on establishing convergence and resilience guarantees for the coupled decision-making, task allocation, and contagious spreading dynamics under time-varying interaction networks. We will also investigate how different network structures and interaction patterns affect collective decision-making and task allocation under contagious malicious attacks. In addition,
we will explore other bio-inspired distributed
defense mechanisms to further improve the
resilience of robot swarms against such attacks.
\bibliographystyle{ieeetr}
\bibliography{IEEEexample}

@article{march2025non,
  title={Non-linear inhibitory responses enhance performance in collective decision-making},
  author={March-Pons, David and Pastor-Satorras, Romualdo and Miguel, M Carmen},
  journal={Communications Physics},
  volume={8},
  number={1},
  pages={119},
  year={2025},
  publisher={Nature Publishing Group UK London}
}

@article{reina2017model,
  title={Model of the best-of-N nest-site selection process in honeybees},
  author={Reina, Andreagiovanni and Marshall, James AR and Trianni, Vito and Bose, Thomas},
  journal={Physical Review E},
  volume={95},
  number={5},
  pages={052411},
  year={2017},
  publisher={APS}
}

@article{bos2012sick,
  title={Sick ants become unsociable},
  author={Bos, N and Lef{\`e}vre, Thierry and Jensen, AB and d’Ettorre, P},
  journal={Journal of Evolutionary Biology},
  volume={25},
  number={2},
  pages={342--351},
  year={2012},
  publisher={Blackwell Publishing Ltd Oxford, UK}
}

@article{seeley2012stop,
  title={Stop signals provide cross inhibition in collective decision-making by honeybee swarms},
  author={Seeley, Thomas D and Visscher, P Kirk and Schlegel, Thomas and Hogan, Patrick M and Franks, Nigel R and Marshall, James AR},
  journal={Science},
  volume={335},
  number={6064},
  pages={108--111},
  year={2012},
  publisher={American Association for the Advancement of Science}
}

@article{hethcote2000mathematics,
  title={The mathematics of infectious diseases},
  author={Hethcote, Herbert W},
  journal={SIAM Review},
  volume={42},
  number={4},
  pages={599--653},
  year={2000},
  publisher={SIAM}
}

@article{gross2006epidemic,
  title={Epidemic dynamics on an adaptive network},
  author={Gross, Thilo and D’Lima, Carlos J Dommar and Blasius, Bernd},
  journal={Physical Review Letters},
  volume={96},
  number={20},
  pages={208701},
  year={2006},
  publisher={APS}
}

@article{leblanc2013resilient,
  title={Resilient asymptotic consensus in robust networks},
  author={LeBlanc, Heath J and Zhang, Haotian and Koutsoukos, Xenofon and Sundaram, Shreyas},
  journal={IEEE Journal on Selected Areas in Communications},
  volume={31},
  number={4},
  pages={766--781},
  year={2013},
  publisher={IEEE}
}

@inproceedings{strobel2018managing,
  author    = {Strobel, Volker and Castell{\'o} Ferrer, Eduardo and Dorigo, Marco},
  title     = {Managing {Byzantine} Robots via Blockchain Technology in a Swarm Robotics Collective Decision Making Scenario},
  booktitle = {Proceedings of the 17th International Conference on Autonomous Agents and Multiagent Systems (AAMAS 2018)},
  pages     = {541--549},
  year      = {2018},
}

@article{list2009independence,
  title={Independence and interdependence in collective decision making: an agent-based model of nest-site choice by honeybee swarms},
  author={List, Christian and Elsholtz, Christian and Seeley, Thomas D},
  journal={Philosophical Transactions of The Royal Society B: Biological Sciences},
  volume={364},
  number={1518},
  pages={755--762},
  year={2009},
  publisher={The Royal Society}
}

@article{march2024honeybee,
  title={Honeybee-like collective decision making in a kilobot swarm},
  author={March-Pons, David and M{\'u}gica, Julia and Ferrero, Ezequiel E and Miguel, M Carmen},
  journal={Physical Review Research},
  volume={6},
  number={3},
  pages={033149},
  year={2024},
  publisher={APS}
}

@article{seeley2006group,
  title={Group decision making in honey bee swarms: When 10,000 bees go house hunting, how do they cooperatively choose their new nesting site?},
  author={Seeley, Thomas D and Visscher, P Kirk and Passino, Kevin M},
  journal={American Scientist},
  volume={94},
  number={3},
  pages={220--229},
  year={2006},
  publisher={JSTOR}
}

@article{lee2019adaptive,
  title={Adaptive approach to regulate task distribution in swarm robotic systems},
  author={Lee, Wonki and Kim, DaeEun},
  journal={Swarm and Evolutionary Computation},
  volume={44},
  pages={1108--1118},
  year={2019},
  publisher={Elsevier}
}

@inproceedings{pang2017self,
  title={Self-organized task allocation in swarm robotics foraging based on dynamical response threshold approach},
  author={Pang, Bao and Zhang, Chengjin and Song, Yong and Wang, Hongling},
  booktitle={Proceedings of the 2017 18th International Conference on Advanced Robotics (ICAR)},
  pages={256--261},
  year={2017},
  organization={IEEE}
}

@article{seeley2008sensory,
  title={Sensory coding of nest-site value in honeybee swarms},
  author={Seeley, Thomas D and Visscher, P Kirk},
  journal={Journal of Experimental Biology},
  volume={211},
  number={23},
  pages={3691--3697},
  year={2008},
  publisher={Company of Biologists}
}

@article{aghbolagh2023coevolutionary,
  title={Coevolutionary dynamics of actions and opinions in social networks},
  author={Aghbolagh, Hassan Dehghani and Ye, Mengbin and Zino, Lorenzo and Chen, Zhiyong and Cao, Ming},
  journal={IEEE Transactions on Automatic Control},
  volume={68},
  number={12},
  pages={7708--7723},
  year={2023},
  publisher={IEEE}
}

@article{leonard2024fast,
  title={Fast and flexible multiagent decision-making},
  author={Leonard, Naomi Ehrich and Bizyaeva, Anastasia and Franci, Alessio},
  journal={Annual Review of Control, Robotics, and Autonomous Systems},
  volume={7},
  year={2024},
  publisher={Annual Reviews}
}

@article{brutschy2014self,
  title={Self-organized task allocation to sequentially interdependent tasks in swarm robotics},
  author={Brutschy, Arne and Pini, Giovanni and Pinciroli, Carlo and Birattari, Mauro and Dorigo, Marco},
  journal={Autonomous Agents and Multi-Agent Systems},
  volume={28},
  number={1},
  pages={101--125},
  year={2014},
  publisher={Springer}
}

@article{shan2023noise,
  title={Noise-resistant and scalable collective preference learning via ranked voting in swarm robotics},
  author={Shan, Qihao and Mostaghim, Sanaz},
  journal={Swarm Intelligence},
  volume={17},
  number={1},
  pages={5--26},
  year={2023},
  publisher={Springer}
}

@article{crosscombe2021collective,
  title={Collective preference learning in the best-of-n problem: From best-of-n to ranking n},
  author={Crosscombe, Michael and Lawry, Jonathan},
  journal={Swarm Intelligence},
  volume={15},
  number={1},
  pages={145--170},
  year={2021},
  publisher={Springer}
}

@inproceedings{grosh2020multi,
  title={Multi-human management of robotic swarms},
  author={Grosh, John R and Goodrich, Michael A},
  booktitle={International Conference on Human-Computer Interaction},
  pages={603--619},
  year={2020},
  organization={Springer}
}

@article{korsah2013comprehensive,
  title={A comprehensive taxonomy for multi-robot task allocation},
  author={Korsah, G Ayorkor and Stentz, Anthony and Dias, M Bernardine},
  journal={The International Journal of Robotics Research},
  volume={32},
  number={12},
  pages={1495--1512},
  year={2013},
  publisher={SAGE Publications Sage UK: London, England}
}

@article{she2022networked,
  title={On a networked {SIS} epidemic model with cooperative and antagonistic opinion dynamics},
  author={She, Baike and Liu, Ji and Sundaram, Shreyas and Par{\'e}, Philip E},
  journal={IEEE Transactions on Control of Network Systems},
  volume={9},
  number={3},
  pages={1154--1165},
  year={2022},
  publisher={IEEE}
}

@article{konrad2018ants,
  title={Ants avoid superinfections by performing risk-adjusted sanitary care},
  author={Konrad, Matthias and Pull, Christopher D and Metzler, Sina and Seif, Katharina and Naderlinger, Elisabeth and Grasse, Anna V and Cremer, Sylvia},
  journal={Proceedings of the National Academy of Sciences},
  volume={115},
  number={11},
  pages={2782--2787},
  year={2018},
  publisher={National Academy of Sciences}
}

@article{casillas2023dynamic,
  title={Dynamic pathogen detection and social feedback shape collective hygiene in ants},
  author={Casillas-P{\'e}rez, Barbara and Bo{\v{d}}ov{\'a}, Katar{\'\i}na and Grasse, Anna V and Tka{\v{c}}ik, Ga{\v{s}}per and Cremer, Sylvia},
  journal={Nature Communications},
  volume={14},
  number={1},
  pages={3232},
  year={2023},
  publisher={Nature Publishing Group UK London}
}

@article{heinze2010moribund,
  title={Moribund ants leave their nests to die in social isolation},
  author={Heinze, J{\"u}rgen and Walter, Bartosz},
  journal={Current Biology},
  volume={20},
  number={3},
  pages={249--252},
  year={2010},
  publisher={Elsevier}
}

@inproceedings{kim2024gternal,
  title={{GTernal: A robot design for the autonomous operation of a multi-robot research testbed}},
  author={Kim, Soobum and Davis, Paden and Yam, Nathan and Coogan, Samuel and Wilson, Sean},
  booktitle={International Symposium on Distributed Autonomous Robotic Systems},
  pages={489--504},
  year={2024},
  organization={Springer}
}

@inproceedings{de2020zealots,
  title={Zealots attack and the revenge of the commons: Quality vs quantity in the best-of-n},
  author={De Masi, Giulia and Prasetyo, Judhi and Tuci, Elio and Ferrante, Eliseo},
  booktitle={Proceedings of the International Conference on Swarm Intelligence (ICSI)},
  pages={256--268},
  year={2020},
  organization={Springer}
}

@inproceedings{canciani2019keep,
  title={Keep calm and vote on: Swarm resiliency in collective decision making},
  author={Canciani, Francesco and Talamali, Mohamed S and Marshall, James AR and Bose, Thomas and Reina, Andreagiovanni},
  booktitle={Proceedings of Workshop Resilient Robot Teams of the 2019 IEEE International Conference on Robotics and Automation (ICRA 2019)},
  volume={4},
  year={2019}
}

@article{koher2019contact,
  title={Contact-based model for epidemic spreading on temporal networks},
  author={Koher, Andreas and Lentz, Hartmut HK and Gleeson, James P and H{\"o}vel, Philipp},
  journal={Physical Review X},
  volume={9},
  number={3},
  pages={031017},
  year={2019},
  publisher={APS}
}

@article{wang2022resilient,
  title={Resilient consensus for multi-agent systems under adversarial spreading processes},
  author={Wang, Yuan and Ishii, Hideaki and Bonnet, Fran{\c{c}}ois and D{\'e}fago, Xavier},
  journal={IEEE Transactions on Network Science and Engineering},
  volume={9},
  number={5},
  pages={3316--3331},
  year={2022},
  publisher={IEEE}
}

@article{mayya2021resilient,
  title={Resilient task allocation in heterogeneous multi-robot systems},
  author={Mayya, Siddharth and D’antonio, Diego S and Salda{\~n}a, David and Kumar, Vijay},
  journal={IEEE Robotics and Automation Letters},
  volume={6},
  number={2},
  pages={1327--1334},
  year={2021},
  publisher={IEEE}
}

@article{zhuang2023spatiotemporal,
  title={Spatiotemporal evolution control of malicious virus propagation in cyber physical systems via {PD} feedback control},
  author={Zhuang, Qianhui and Xiao, Min and Ding, Jie and Yang, Qinmin and Cao, Jinde and Zheng, Wei Xing},
  journal={IEEE Transactions on Control of Network Systems},
  volume={11},
  number={3},
  pages={1562--1575},
  year={2023},
  publisher={IEEE}
}

@inproceedings{bayiz2025optimal,
  title={Optimal Prebunking Delivery Against Misinformation Propagation on Social Networks},
  author={Bayiz, Yigit Ege and Topcu, Ufuk},
  booktitle={Proceedings of the 64th IEEE  Conference on Decision and Control (CDC)},
  pages={2850--2857},
  year={2025},
  organization={IEEE}
}

@article{wilson2020robotarium,
  author={Wilson, Sean and Glotfelter, Paul and Wang, Li and Mayya, Siddharth and Notomista, Gennaro and Mote, Mark and Ames, Aaron D. and Feron, Eric and Egerstedt, Magnus},
  journal={IEEE Control Systems Magazine}, 
  title={The Robotarium: Globally Impactful Opportunities, Challenges, and Lessons Learned in Remote-Access, Distributed Control of Multirobot Systems}, 
  year={2020},
  volume={40},
  number={1},
  pages={26-44},
  doi={10.1109/MCS.2019.2949005}
}

@article{strobel2020blockchain,
  title={Blockchain technology secures robot swarms: A comparison of consensus protocols and their resilience to {Byzantine} robots},
  author={Strobel, Volker and Castell{\'o} Ferrer, Eduardo and Dorigo, Marco},
  journal={Frontiers in Robotics and AI},
  volume={7},
  pages={54},
  year={2020},
  publisher={Frontiers Media SA}
}

@inproceedings{ebert2018multi,
  title={Multi-feature collective decision making in robot swarms},
  author={Ebert, Julia T and Gauci, Melvin and Nagpal, Radhika},
  booktitle={Proceedings of the 17th International Conference on Autonomous Agents and MultiAgent Systems (AAMAS)},
  pages={1711--1719},
  year={2018}
}

@article{zakir2026bio,
  title={Bio-inspired decision making in robot swarms under biases},
  author={Zakir, Raina and Carletti, Timoteo and Dorigo, Marco and Reina, Andreagiovanni},
  journal={Nature Communications},
  year={2026},
  publisher={Nature Publishing Group UK London}
}

@article{reina2023cross,
  title={Cross-inhibition leads to group consensus despite the presence of strongly opinionated minorities and asocial behaviour},
  author={Reina, Andreagiovanni and Zakir, Raina and De Masi, Giulia and Ferrante, Eliseo},
  journal={Communications Physics},
  volume={6},
  number={1},
  pages={236},
  year={2023},
  publisher={Nature Publishing Group UK London}
}

@inproceedings{cai2022geometry,
  title={A geometry-sensitive quorum sensing algorithm for the best-of-n site selection problem},
  author={Cai, Grace and Lynch, Nancy},
  booktitle={Proceedings of the International Conference on Swarm Intelligence (ICSI)},
  pages={1--13},
  year={2022},
  organization={Springer}
}

@article{prasetyo2019collective,
  title={Collective decision making in dynamic environments},
  author={Prasetyo, Judhi and De Masi, Giulia and Ferrante, Eliseo},
  journal={Swarm Intelligence},
  volume={13},
  number={3},
  pages={217--243},
  year={2019},
  publisher={Springer}
}

@article{stroeymeyt2018social,
  title={Social network plasticity decreases disease transmission in a eusocial insect},
  author={Stroeymeyt, Nathalie and Grasse, Anna V and Crespi, Alessandro and Mersch, Danielle P and Cremer, Sylvia and Keller, Laurent},
  journal={Science},
  volume={362},
  number={6417},
  pages={941--945},
  year={2018},
  publisher={American Association for the Advancement of Science}
}

@article{stockmaier2021infectious,
  title={Infectious diseases and social distancing in nature},
  author={Stockmaier, Sebastian and Stroeymeyt, Nathalie and Shattuck, Eric C and Hawley, Dana M and Meyers, Lauren Ancel and Bolnick, Daniel I},
  journal={Science},
  volume={371},
  number={6533},
  pages={eabc8881},
  year={2021},
  publisher={American Association for the Advancement of Science}
}

@article{strobel2023robot,
  title={Robot swarms neutralize harmful {Byzantine} robots using a blockchain-based token economy},
  author={Strobel, Volker and Pacheco, Alexandre and Dorigo, Marco},
  journal={Science Robotics},
  volume={8},
  number={79},
  pages={eabm4636},
  year={2023},
  publisher={American Association for the Advancement of Science}
}

@article{mishra2013mathematical,
  title={Mathematical model on the transmission of worms in wireless sensor network},
  author={Mishra, Bimal Kumar and Keshri, Neha},
  journal={Applied Mathematical Modelling},
  volume={37},
  number={6},
  pages={4103--4111},
  year={2013},
  publisher={Elsevier}
}

@article{li2023behavioural,
  title={Behavioural individuality determines infection risk in clonal ant colonies},
  author={Li, Zimai and Bhat, Bhoomika and Frank, Erik T and Oliveira-Honorato, Thalita and Azuma, Fumika and Bachmann, Val{\'e}rie and Parker, Darren J and Schmitt, Thomas and Economo, Evan P and Ulrich, Yuko},
  journal={Nature Communications},
  volume={14},
  number={1},
  pages={5233},
  year={2023},
  publisher={Nature Publishing Group UK London}
}

@article{brambilla2013swarm,
  title={Swarm robotics: A review from the swarm engineering perspective},
  author={Brambilla, Manuele and Ferrante, Eliseo and Birattari, Mauro and Dorigo, Marco},
  journal={Swarm Intelligence},
  volume={7},
  number={1},
  pages={1--41},
  year={2013},
  publisher={Springer}
}

@article{valentini2017best,
  title={The best-of-n problem in robot swarms: Formalization, state of the art, and novel perspectives},
  author={Valentini, Gabriele and Ferrante, Eliseo and Dorigo, Marco},
  journal={Frontiers in Robotics and AI},
  volume={4},
  pages={9},
  year={2017},
  publisher={Frontiers Media SA}
}

@article{seeley2004group,
  title={Group decision making in nest-site selection by honey bees},
  author={Seeley, Thomas D and Kirk Visscher, P},
  journal={Apidologie},
  volume={35},
  number={2},
  pages={101--116},
  year={2004}
}

@article{ward2008quorum,
  title={Quorum decision-making facilitates information transfer in fish shoals},
  author={Ward, Ashley JW and Sumpter, David JT and Couzin, Iain D and Hart, Paul JB and Krause, Jens},
  journal={Proceedings of the National Academy of Sciences},
  volume={105},
  number={19},
  pages={6948--6953},
  year={2008},
  publisher={National Academy of Sciences}
}

@article{conradt2005consensus,
  title={Consensus decision making in animals},
  author={Conradt, Larissa and Roper, Timothy J},
  journal={Trends in Ecology \& Evolution},
  volume={20},
  number={8},
  pages={449--456},
  year={2005},
  publisher={Elsevier}
}

\onecolumn
\setcounter{section}{0}
\renewcommand{\thesection}{SI-\Alph{section}}
\numberwithin{equation}{section}
\renewcommand{\theequation}{\thesection.\arabic{equation}}

\begin{landscape}
\pagenumbering{arabic}
\renewcommand{\thepage}{SI-\arabic{page}}

\section{Comparison of representative related work}
\label{Table_related_work}
\begingroup
\centering
\captionof{table}{Comparison of representative related work
with the three main objectives of this paper.
Joint decision and allocation refers to the integration
of task selection and agent allocation.}
\small
\renewcommand{\arraystretch}{1.8}
\setlength{\tabcolsep}{3pt}

\begin{tabular*}{\linewidth}{@{\extracolsep{\fill}}
>{\raggedright\arraybackslash}p{3.3cm}
>{\raggedright\arraybackslash}p{2.9cm}
*{8}{c}
@{}}
\hline

\textbf{Research direction}
&
\textbf{Representative works}
&
\shortstack{\textbf{Multiple-task}\\\textbf{selection}}
&
\shortstack{\textbf{Task}\\\textbf{allocation}}
&
\shortstack{\textbf{Joint decision}\\\textbf{\& allocation}}
&
\shortstack{\textbf{Malicious}\\\textbf{behavior}}
&
\shortstack{\textbf{Contagious}\\\textbf{state}}
&
\shortstack{\textbf{Coupled with}\\\textbf{decision/allocation}}
&
\shortstack{\textbf{Influence}\\\textbf{mitigation}}
&
\shortstack{\textbf{Spread}\\\textbf{mitigation}}
\\
\hline

\multicolumn{10}{@{}l}{
\textbf{Objective 1: Collective decision-making and task allocation}
}\\[2pt]

Best-of-$n$ decision
&
\cite{valentini2017best,reina2017model,
prasetyo2019collective,cai2022geometry,reina2023cross}
&
-- & -- & -- & -- & -- & -- & -- & --
\\

Multiple-option selection/ranking
&
\cite{crosscombe2021collective,shan2023noise,grosh2020multi}
&
\checkmark & -- & -- & -- & -- & -- & -- & --
\\

Multi-robot task allocation
&
\cite{korsah2013comprehensive,brutschy2014self,
mayya2021resilient}
&
-- & \checkmark & -- & -- & -- & -- & -- & --
\\
\hline

\multicolumn{10}{@{}l}{
\textbf{Objective 2: Contagious malicious behavior}
}\\[2pt]

Malicious/Byzantine robots
&
\cite{strobel2018managing,strobel2020blockchain,
strobel2023robot,mayya2021resilient}
&
-- & -- & -- & \checkmark & -- & -- & -- & --
\\

Malicious-virus spreading
&
\cite{mishra2013mathematical,zhuang2023spatiotemporal}
&
-- & -- & -- & \checkmark & \checkmark & -- & -- & --
\\

Adversarial spreading
&
\cite{wang2022resilient}
&
-- & -- & -- & \checkmark & \checkmark
& \checkmark & \checkmark & --
\\

Information spreading
&
\cite{bayiz2025optimal}
&
-- & -- & -- & \checkmark & \checkmark
& -- & \checkmark & \checkmark
\\
\hline

\multicolumn{10}{@{}l}{
\textbf{Objective 3: Distributed defense}
}\\[2pt]

Resilience against malicious agents
&
\cite{strobel2018managing,strobel2020blockchain,
strobel2023robot,mayya2021resilient}
&
-- & -- & -- & \checkmark & --
& -- & \checkmark & --
\\

Resilient consensus under spreading attacks
&
\cite{wang2022resilient}
&
-- & -- & -- & \checkmark & \checkmark
& \checkmark & \checkmark & --
\\

Adaptive epidemic mitigation
&
\cite{gross2006epidemic}
&
-- & -- & -- & -- & \checkmark
& -- & -- & \checkmark
\\

Biological adaptive response
&
\cite{stroeymeyt2018social,stockmaier2021infectious}
&
-- & -- & -- & -- & \checkmark
& -- & -- & \checkmark
\\
\hline

\textbf{This work}
&
\textbf{Integrated robot-swarm framework}
&
\checkmark & \checkmark & \checkmark
& \checkmark & \checkmark & \checkmark
& \checkmark & \checkmark
\\
\hline
\end{tabular*}

\par\smallskip
\noindent\parbox[t]{\linewidth}{%
  \raggedright
  Bracketed numbers refer to the reference list in the main manuscript.%
}\par
\endgroup

\end{landscape}

\twocolumn
\renewcommand{\thepage}{SI-\arabic{page}}

\clearpage
\section{Proof of Proposition~\ref{prop_recruit_reliability}}
\label{sec_append_prop_recruit_reliability}
\begin{proof}
Consider a desired site $g\in \mathcal{K}_m^*$ and a common site $b\in\mathcal{K}\setminus \mathcal{K}^*_m$. Consider the 
 adoption probability of agent~$i$ for sites~$g$ and~$b$ through~\eqref{eq_adopt_pro} of the main manuscript, where the denominator is common to all candidate sites. \textcolor{black}{Then,} 
$p^{\mathrm{adopt}}_{ig}(t)\leq p^{\mathrm{adopt}}_{ib}(t)$ if and only if $b_{ig}(t)\leq b_{ib}(t)$. 
Thus, we study the recruitment evidence of agent $i$ for sites $g$ and $b$, i.e., $b_{ig}(t)$ and $b_{ib}(t)$ in~\eqref{eq_recuitment_agent_site} of the main manuscript.


Consider the \textcolor{black}{neighborhood} set of agent $i$ given by $\mathcal{N}_i(t)$. For each $\ell\in\mathcal{N}_i(t)$,
we define 
\begin{align*}
Y^{gb}_{\ell}(t)=\boldsymbol{1}\{s_{\ell}(t)=g\}-\boldsymbol{1}\{s_{\ell}(t)=b\}. 
\end{align*}
Since each agent can only advocate at most one site, $Y^{gb}_{\ell}(t)\in\{-1,0,1\}$.
Moreover, we have 
\begin{align*}
\widehat{f}_{ig}(t)-\widehat{f}_{ib}(t)=\frac{1}{d}\sum_{\ell\in\mathcal{N}_i(t)}Y^{gb}_{\ell}(t).    
\end{align*}
Under Assumption~\ref{Assum_local_sampling} and~\eqref{eq_assum_1} of the main manuscript, we have
\begin{align}
\label{eq_exp_E_Ygb}
\mathbb{E}[Y^{gb}_{\ell}(t)\mid d_i(t)=d]=f_g(t)-f_b(t).    
\end{align}
Hence, based on~\eqref{eq_recuitment_agent_site} of the main manuscript, we have 
\begin{align}
\label{eq_Delta_gb_Expect}
    &\mathbb{E}[b_{ig}(t)-b_{ib}(t)\mid d_i(t)=d]
    \nonumber \\&=(1-\lambda)(\pi_g-\pi_b)+\lambda(f_g(t)-f_b(t))
    =\Delta_{gb}(t).
\end{align}
Thus, we have 
\begin{align*}
&b_{ig}(t)-b_{ib}(t) =
    (1-\lambda)(\pi_g-\pi_b)+\lambda(\frac{1}{d}\sum_{\ell\in\mathcal{N}_i(t)}Y^{gb}_{\ell}(t))\\
&=   \Delta_{gb}(t)+ \lambda(\frac{1}{d}\sum_{\ell\in\mathcal{N}_i(t)}Y^{gb}_{\ell}(t)-(f_g(t)-f_b(t))).
\end{align*}
An incorrect recruitment ordering occurs when
$b_{ig}(t)-b_{ib}(t)\leq0$. Based on~\eqref{eq_exp_E_Ygb}, this condition can be written as
\begin{align*}
\frac{1}{d}
\sum_{\ell\in\mathcal{N}_i(t)}
\left(
Y^{gb}_{\ell}(t)-\mathbb{E}[Y^{gb}_{\ell}(t)\mid d_i=d]
\right)
\leq
-\frac{\Delta_{gb}(t)}{\lambda}.
\end{align*}
Since $Y^{gb}_\ell(t)$ for all $\ell\in\mathcal{N}_i(t)$ are conditionally independent under Assumption~\ref{Assum_local_sampling} and satisfy $Y^{gb}_{\ell}(t)\in[-1,1]$, Hoeffding's inequality yields 
\begin{align}
    &p(b_{ig}(t)-b_{ib}(t)\leq 0 \mid  d_i(t)=d )\\
    &\leq
    \exp\left(-\frac{d\Delta^2_{gb}(t)}{2\lambda^2}\right). \label{eq_recruitment_high_pro}
\end{align}
Based on the condition that
$\Delta_{gb}(t)\geq \underline{\Delta}(t)>0$, we have 
$\Delta^2_{gb}(t)\geq \underline{\Delta}^2(t)$. Further, there are $m(n-m)$ possible pairs consisting of one desired site and one common site. Hence, we apply the union bound to~\eqref{eq_recruitment_high_pro} to obtain 
\begin{align*}
    p(\varepsilon_i(t) =1\mid  d_i(t)=d )\leq m(n-m)\exp(-\frac{d\underline{\Delta}^2(t)}{2\lambda^2}).
\end{align*}
\end{proof}

\section{Proof of Proposition~\ref{prop_quorum_reliability}}
\label{Appen_proof_prop_quorum_reliability}
\begin{proof}
    Consider a desired site $g\in\mathcal{K}_m^*$. For each neighbor
$\ell\in\mathcal{N}_i(t)$ of agent $i\in\mathcal{V}$, we define
\begin{align*}
Z_{\ell g}(t) = \boldsymbol{1}\{s_\ell(t)=g\} +
\boldsymbol{1}\{y_\ell(t)=1,\;k_\ell(t)=g\}.
\end{align*}
Since an agent cannot simultaneously be in the advocating and committed states, $Z_{\ell g}(t)\in\{0,1\}$. The local support count for site~$g$ by agent~$i$ is $\sigma_{ig}(t)=\sum_{\ell\in\mathcal{N}_i(t)}Z_{\ell g}(t)$. Under Assumption~\ref{Assum_local_sampling}, conditional on
$d_i(t)=d$, the variables $Z_{\ell g}(t)$ are conditionally independent with
$\mathbb{E}[Z_{\ell g}(t)\mid d_i(t)=d
]=h_g(t)$, where $h_g(t)$ is the fraction of agents in the population supporting site~$g$ defined in~\eqref{eq_h_j} of the main manuscript.
Thus, $\mathbb{E}[\frac{\sigma_{ig}(t)}{d}  \mid  d_i(t)=d]=h_g(t)$.

If site $g$ is not open after the quorum update, then~\eqref{eq_open_state} of the main manuscript implies that
$\sigma_{ig}(t)<Q_g^{\mathrm{start}}$. Based on~\eqref{eq_normalized_quorum_margin} of the main manuscript,  
we have that 
\begin{align*}
\frac{\sigma_{ig}(t)}{d}-h_g(t)<-\eta_g(t).    
\end{align*}
Further, the variables $Z_{\ell g}(t)$ for  $\ell\in\mathcal{N}_i(t)$ are conditionally independent under Assumption~\ref{Assum_local_sampling} and satisfy
$Z_{\ell g}(t)\in[0,1]$. Hence, Hoeffding's inequality gives
\begin{align}
    &p(\sigma_{ig}(t)<Q^{\mathrm{start}}_g \mid d_i(t)=d)\\
    &\leq \exp (-2d\eta^2_g(t)).
\label{eq_local_quoram_individual_pro}
\end{align}
The inequality bounds the probability that the locally observed support of one desired site $g\in\mathcal{K}^*_m$ falls below its opening threshold for agent $i\in\mathcal{V}$. 

Now consider all desired sites in $\mathcal{K}^*_m$. If every desired site is open locally after the quorum update, then
$\mathcal{K}_m^*\subseteq\mathcal{O}_i(t+1)$. Since the sites in $\mathcal{K}_m^*$ are the $m$ sites with the highest quality, ordering the locally open sites according to their qualities gives $\Omega_i(t+1)=\mathcal{K}_m^*$.
Therefore,
\begin{align*}
    \mathcal{Q}_i(t+1)\subseteq \bigcup_{g\in\mathcal{K}_m^*}\{\sigma_{ig}(t)<Q^{\mathrm{start}}_g\}.
\end{align*}
We apply the union bound with~\eqref{eq_local_quoram_individual_pro} to obtain
\begin{align*}
&p(\mathcal{Q}_i(t+1) \mid d_i(t)=d) \leq \sum_{g\in\mathcal{K}^*_m}p(\sigma_{ig}(t)
<Q^{\mathrm{start}}_g \mid d_i(t)=d) \\
&\leq \sum_{g\in\mathcal{K}^*_m} \exp(-2d\eta^2_g(t)).   
\end{align*}
In addition, if $\eta_g(t)\geq \eta$ for every desired site, then
\begin{align*}
p(\mathcal{Q}_i(t+1) \mid d_i(t)=d) \leq m\exp(-2d\eta^2).
\end{align*}
\end{proof}
\section{Proof of Lemma~\ref{Lem_inhibition}}
\label{Appen_proof_Lem_inhibition}
\begin{proof}
Based on~\eqref{eq_stop_adv} of the main manuscript, we have 
$p^{\mathrm{stop}}_{ij}(t)
=
1-(1-\beta_{ij}^{\mathrm{eff}}(t))^{\nu_{ij}(t)}$.
Thus, for fixed $t$ and $\nu_{ij}(t)\geq 1$, we have
\begin{align*}
\frac{\partial p^{\mathrm{stop}}_{ij}(t)}
{\partial \beta_{ij}^{\mathrm{eff}}}
=
\nu_{ij}(t)
(1-\beta^{\mathrm{eff}}_{ij}(t))^{\nu_{ij}(t)-1}
\geq 0,
\end{align*}
where $0\leq\beta^{\mathrm{eff}}_{ij}(t)\leq 1$ by definition
in~\eqref{eq_beta_eff} of the main manuscript. When $\nu_{ij}(t)=0$, we have
$p^{\mathrm{stop}}_{ij}(t)=0$.
Further, according to~\eqref{eq_beta_eff} of the main manuscript,
$\beta^{\mathrm{eff}}_{ij}(t)$ is non-decreasing in the inhibition
strength $\beta$. Thus, $p^{\mathrm{stop}}_{ij}(t)$ is non-decreasing
in $\beta$.

Then, we consider two local rival counts
$\nu_2\geq\nu_1$ for fixed $d_i(t)$. Based on~\eqref{eq_rival_count} of the main manuscript,
the corresponding local rival fractions satisfy
\begin{align*}
\phi(\nu_2)
=
\frac{\nu_2}{\max\{1,d_i(t)\}}
\geq
\frac{\nu_1}{\max\{1,d_i(t)\}}
=
\phi(\nu_1).
\end{align*}
Since $g_\beta$ in~\eqref{eq_beta_eff} of the main manuscript is non-decreasing in its
second argument, we have
$\beta^{\mathrm{eff}}(\nu_2)
\geq
\beta^{\mathrm{eff}}(\nu_1)$.
Therefore,
\begin{align*}
1-
\left(
1-\beta^{\mathrm{eff}}(\nu_2)
\right)^{\nu_2}
&\geq
1-
\left(
1-\beta^{\mathrm{eff}}(\nu_1)
\right)^{\nu_2}\\
&\geq
1-
\left(
1-\beta^{\mathrm{eff}}(\nu_1)
\right)^{\nu_1}.
\end{align*}
Thus, $p^{\mathrm{stop}}_{ij}(t)$ is also non-decreasing with respect to
the number of local rivals $\nu_{ij}(t)$.
\end{proof}

\section{Proof of Lemma~\ref{lem:allocation_feedback}}
\label{Appen_proof_Lemma_allocation_feedback}
\begin{proof}
Based on~\eqref{eq_commit_prob} of the main manuscript, when
$c_{ij}(t)<L_j$, we have ${p^{\mathrm{com}}_{ij}(t)=1}$. When $L_j\leq c_{ij}(t)<H_j$, we have
\begin{align*}
p^{\mathrm{com}}_{ij}(t)
=
\left(
\frac{H_j-c_{ij}(t)}
{H_j-L_j}
\right)^{\alpha_c}.
\end{align*}
Since $\alpha_c>0$, the term
$\frac{H_j-c_{ij}(t)}{H_j-L_j}$ decreases as $c_{ij}(t)$ increases.
Thus, $p^{\mathrm{com}}_{ij}(t)$ is non-increasing with respect to
$c_{ij}(t)$ within $[L_j,H_j)$. When
$c_{ij}(t)\geq H_j$, we have
$p^{\mathrm{com}}_{ij}(t)=0$. Therefore,
$p^{\mathrm{com}}_{ij}(t)$ is non-increasing with respect to the
local occupancy $c_{ij}(t)$.

For the release rule, based on~\eqref{eq_release_prob} of the main manuscript, we have
\begin{align*}
\delta^+_{ij}(t)
=
\max\{c_{ij}(t)-H_j,0\}.
\end{align*}
When $c_{ij}(t)\leq H_j$, we have
$\delta^+_{ij}(t)=0$. Based on~\eqref{eq_release_prob} of the main manuscript and
the property $g_{\mathrm{rel}}(0)=0$, we have
\begin{align*}
p^{\mathrm{rel}}_{ij}(t)
=
g_{\mathrm{rel}}(0)
=
0.
\end{align*}
When $c_{ij}(t)>H_j$, we have
\begin{align*}
\delta^+_{ij}(t)
=
c_{ij}(t)-H_j>0.
\end{align*}
Thus, $\delta^+_{ij}(t)$ increases as $c_{ij}(t)$ increases.
Since $g_{\mathrm{rel}}(\cdot)$ is non-decreasing, $p^{\mathrm{rel}}_{ij}(t)$ is also non-decreasing with respect to
$c_{ij}(t)$. Further, since
$g_{\mathrm{rel}}(z)>0$ for all $z>0$, we have
$p^{\mathrm{rel}}_{ij}(t)>0$ whenever $c_{ij}(t)>H_j$.
\end{proof}

\section{Proof of Proposition~\ref{prop_defense}}
\label{Appen_proof_prop_defense}
\begin{proof}
For notational simplicity, we omit the time argument in the following analysis.
Based on~\eqref{eq_weighted_margin} of the main manuscript, 
differentiating~$F_{i,gb}(w_I)$ with respect to $w_I$ gives 
\begin{align*}
 \frac{\partial F_{i,gb}}{\partial w_I}= - \frac{k_i^I(d_i^{\mathrm{SR}}+A_{i,gb})}{(d_i^{\mathrm{SR}}+w_Ik_i^I)^2}.   
\end{align*}
Since $a_{ig}^{\mathrm{SR}}\geq0$ and
$a_{ib}^{\mathrm{SR}}\leq d_i^{\mathrm{SR}}$, we have
\begin{align*}
A_{i,gb}
=a_{ig}^{\mathrm{SR}}-a_{ib}^{\mathrm{SR}}
\geq-d_i^{\mathrm{SR}}.    
\end{align*}
Therefore, $d_i^{\mathrm{SR}}+A_{i,gb}\geq0$, which gives $\frac{\partial F_{i,gb}}{\partial w_I}\leq0$.
Hence, decreasing $w_I$ does not decrease $F_{i,gb}$. Based on~\eqref{eq_defense_margin} of the main manuscript, it also does not decrease the recruitment evidence for the desired site relative to the undesired site.

For transmission mitigation, based on~\eqref{eq_defense_infection} of the main manuscript, for $k_i^I(t)\geq1$,
differentiating with respect to $\mu$ gives
\begin{align*}
\frac{\partial p_i^{\mathrm{inf},D}}{\partial\mu}=k_i^I\beta_I(1-\beta_I\mu)^{k_i^I-1}\geq0.
\end{align*}
When $k_i^I(t)=0$, we have $p_i^{\mathrm{inf},D}(t)=0$ for all $\mu$.
Thus, the transmission probability is non-decreasing with respect to~$\mu$. Therefore, decreasing~$\mu$ does not increase the probability that a susceptible agent becomes infected.

Finally, for a susceptible agent~$i$ and a fixed local configuration,
the repulsive component added to the motion
in~\eqref{eq_defense_motion} of the main manuscript is
$\eta_{\mathrm{rep}}\mathbf r_i^I(t)$,
with magnitude
$\eta_{\mathrm{rep}}\|\mathbf r_i^I(t)\|$.
Therefore, when $\mathbf r_i^I(t)\neq\mathbf 0$, increasing
$\eta_{\mathrm{rep}}$ increases the magnitude of the repulsive component.
\end{proof}







\end{document}